%% file: main.tex
\pdfoutput=1
\IfFileExists{elsarticle.cls}{%
  \documentclass[preprint,12pt]{elsarticle}%
}{%
  \documentclass[12pt]{article}%
  \usepackage{elsshim}%
}

\usepackage[T1]{fontenc}
\usepackage[utf8]{inputenc}
\usepackage{amsmath,amssymb,bm}
\usepackage{graphicx}
\usepackage{tikz}
\usepackage{booktabs,multirow}
\usepackage{xcolor}
\usepackage[hidelinks]{hyperref}
\usepackage[capitalise,noabbrev]{cleveref}

\input{macros}
\journal{International Journal of Heat and Fluid Flow}

\newif\ifanon \anonfalse

\begin{document}

\begin{frontmatter}

\title{Pressure-driven dosing of a passive scalar in an H-shaped microchannel:
observability, physical limits and robustness of optimal controls}

\ifanon\else
\author[qs]{Bartosz G\'orecki}
\author[pw]{Jacek Szumbarski\corref{cor}}
\ead{jacek.szumbarski@pw.edu.pl}
\cortext[cor]{Corresponding author}
\affiliation[pw]{organization={Institute of Aeronautics and Applied Mechanics, Faculty of Power and
  Aeronautical Engineering, Warsaw University of Technology},
  addressline={Nowowiejska 24}, postcode={00-665}, city={Warsaw}, country={Poland}}
\affiliation[qs]{organization={QuickerSim Sp. z o.o.}, city={Warsaw}, country={Poland}}

\fi

\begin{abstract}
\input{sec_abstract}
\end{abstract}


\end{frontmatter}

\input{sec_intro}
\input{sec_model}
\input{sec_adjoint}
\input{sec_numerics}
\input{sec_results}
\input{sec_conclusions}

\ifanon
\else
\section*{Data availability}
The Python code used to produce all results (solver, discrete and continuous adjoint, optimisation
driver, verification tests and plotting scripts) is openly available at
\url{https://github.com/jszumbarski/hmix} under the BSD 3-Clause licence. The computed data
underlying the figures and tables are attached to release v1.0 of this repository under the
CC~BY~4.0 licence. An archived version of the code and data with a DOI will be provided upon
acceptance.

\section*{CRediT authorship contribution statement}
\textbf{Bartosz Górecki:} Conceptualization, Methodology, Software, Investigation, Writing --
review \& editing. \textbf{Jacek Szumbarski:} Conceptualization, Methodology, Software,
Validation, Formal analysis, Investigation, Visualization, Writing -- original draft, Writing --
review \& editing, Supervision.

\section*{Declaration of competing interest}
The authors declare that they have no known competing financial interests or personal
relationships that could have appeared to influence the work reported in this paper.

\section*{Funding}
This research did not receive any specific grant from funding agencies in the public, commercial,
or not-for-profit sectors.

\fi

\section*{Declaration of generative AI and AI-assisted technologies in the\\ manuscript preparation process}
During the preparation of this work the authors used Claude (Anthropic) in order to assist in
writing and testing the Python implementation of the solver, the adjoint and the optimisation
driver, in planning and analysing the numerical experiments, in the literature search, and in
drafting and editing the text of the manuscript. All numerical results were produced on the
authors' computer and checked by the authors (including Taylor tests and convergence studies).
The figures presenting computational results were generated directly from the computed data with
Python scripts written with the assistance of the tool; no image was generated or altered by an AI
tool. The mesh figure was drawn by the authors from mesh data exported from the computational mesh by
such a script; the sketch of the computational domain was drawn by the
authors without the use of AI tools. After using this tool, the authors reviewed and
edited the content as needed and take full responsibility for the content of the published
article.

\appendix
\input{app_adjoint}

\bibliographystyle{elsarticle-num}
\bibliography{refs}

\end{document}

%% file: macros.tex
\newcommand{\vu}{\bm{u}}          
\newcommand{\vv}{\bm{v}}          
\newcommand{\vw}{\bm{w}}          
\newcommand{\vn}{\bm{n}}          

\newcommand{\ud}{\,\mathrm{d}}
\newcommand{\dd}{\mathrm{d}}
\newcommand{\pd}[2]{\frac{\partial #1}{\partial #2}}
\newcommand{\dn}[1]{\frac{\partial #1}{\partial n}}
\newcommand{\grad}{\nabla}
\newcommand{\dive}{\nabla\!\cdot\!}
\newcommand{\Lap}{\Delta}
\renewcommand{\Re}{\mathrm{Re}}
\newcommand{\Pe}{\mathrm{Pe}}
\newcommand{\Jt}{\widetilde{J}}
\newcommand{\Om}{\Omega}
\newcommand{\Sone}{S_1}
\newcommand{\Stwo}{S_2}
\newcommand{\Sthree}{S_3}
\newcommand{\Sfour}{S_4}
\newcommand{\Pst}{P_{\ast}}
\newcommand{\Qd}{Q_{\mathrm{d}}}
\newcommand{\Fl}{F}               
\makeatletter
\@ifclassloaded{elsarticle}{\newcommand{\appref}[1]{\ref{#1}}}{\newcommand{\appref}[1]{Appendix~\ref{#1}}}
\makeatother

%% file: sec_abstract.tex
Varying the pressure at the ports of a microfluidic device allows a dissolved substance to be
delivered with a prescribed time history. We study this dosing problem in an H-shaped
microchannel, where the scalar flux through one outlet is controlled by the pressure at the other,
and ask which features of the optimal controls are dictated by the transport in the device. The
pressure acts on the flux directly, through the flow rate, only while the scalar passes the
outlet, and otherwise with a delay, through the scalar diverted into the connecting channel and
dispersed on its way. The flux thus reveals the level of the control far better than its timing,
and features preceding the arrival of the scalar remain practically unobservable, however closely
the target is matched. Such features are not physical; penalties matched to the type of control
remove them and make the reconstruction robust to noisy data. With non-negative pressures, dosing
is limited by the wash-out of the scalar already diverted; suction at the control outlet reverses
the flow in the connecting channel and reduces the residual by up to two orders of magnitude. An
actuator delay costs the same for every control that fits the data, growing quadratically with
the delay: actuator timing, not the accuracy of the optimisation, limits the dosing accuracy. The
controls are computed with an exact discrete adjoint of the unsteady flow and transport equations.

%% file: sec_intro.tex
\section{Introduction}\label{sec:intro}

\subsection{Motivation}\label{sec:motivation}

In microfluidic devices the flow is laminar, and the transport of dissolved species is governed by
advection and molecular diffusion \cite{Stone2004,SquiresQuake2005}. A classical configuration is
the H-shaped channel junction, in which two streams are brought into contact over a controlled
length and exchange species by diffusion only. It was introduced as the H-filter for
membrane-less extraction and as the related T-sensor for diffusion-based assays
\cite{WeiglYager1999,Kamholz1999}. In cell biology and drug testing, however, the goal is often
not a steady concentration field but a prescribed \emph{time history} of the concentration, or of
the amount of a substance, delivered to a given location
\cite{Lin2004LabChip,Garrison2018,KahvaziZadeh2023}. A natural actuator for such dynamic dosing is
the pressure imposed at the ports of the device, which redistributes the flow between the branches
of the channel network. This motivates the model problem studied here: an H-shaped duct in which
the flux of a passive scalar through one outlet has to follow a prescribed history, and the only
control is the time-dependent pressure at the other outlet.

Designing such a pressure history is an inverse problem. The dosed substance is observed only at
the outlet, after it has been carried through the flow and spread by diffusion, so that the
relation between the actuation and the observed response is strongly smoothing: fast components of
the control are damped on their way and are almost invisible in the response. Many different
pressure histories therefore produce nearly the same dosing, and computed optimal controls may
contain features of no physical significance. This raises the questions that guide the present
study. Which features of the control are actually determined by the dosing history, and why? What
limits the dosing that can be achieved? And which properties of a control matter when it is
realised by an imperfect actuator?

The study is a proof and analysis of the concept rather than a simulation of a particular device.
We therefore deliberately use a two-dimensional model at moderate Reynolds and P\'eclet numbers. It
retains the mechanisms on which pressure-driven dosing rests---redistribution of the flow between
the branches, recirculation in the connecting channel, advective transport and diffusive dispersion
of the scalar---while keeping a forward and adjoint solution cheap enough for the hundreds of
optimisations, the full singular value decomposition of the control-to-flux map and the
robustness study reported below. These mechanisms are not specific to two dimensions; quantitative
predictions for a particular device would require a three-dimensional model of its geometry, to
which the method applies without change.

\subsection{Literature review}\label{sec:literature}

\paragraph{Pressure-driven generation of concentration waveforms}
Two experimental studies use exactly the type of actuation considered here. Kuczenski et al.\
\cite{Kuczenski2009} built a ``chemical signal generator'' in which the interface between two
co-flowing laminar streams is moved across the channel by feedback control of the driving
pressures, so that cells adhering to the wall are exposed to continuously varying concentration
waveforms. The pressure signal is obtained by feedback in the pumping system rather than computed
from a model of the transport in the device.
Chen et al.\ \cite{Chen2010} introduced hydrodynamic gating: by switching the relative pressures at
the ports of a channel junction, a sample stream is directed into or away from a separation
channel, which produces short, well-defined sample plugs. This is, in essence, a switching control
of the flux through one branch, the same class of controls as our discontinuous test case. Other
waveform generators rely on valves or on pulse-width modulation of the inflows
\cite{Lin2004LabChip,Garrison2018}; see \cite{KahvaziZadeh2023} for a review. In all these works the
actuation signal is designed heuristically or by feedback. To our knowledge, the pressure history
needed to obtain a prescribed dosing history has not been computed systematically from the full
unsteady convection--diffusion dynamics of the device.

\paragraph{Optimal flow control and the adjoint method}
Mathematically, the problem is one of optimal boundary control of the unsteady Navier--Stokes
equations coupled with a convection--diffusion equation, for which the theory and the adjoint
method are well established \cite{AbergelTemam1990,GunzburgerManservisi2000,Gunzburger2003,
GilesPierce2000,Hinze2009}; adjoint-based control and design of flows have been applied widely, e.g.\
in \cite{Bewley2001,Kontoleontos2013,Othmer2008}. Closest to the present setting is the recent
analysis of Vexler and Wagner \cite{VexlerWagner2025}, who proved well-posedness of optimal control
problems for the time-dependent Navier--Stokes equations in which the control enters through an
inhomogeneous do-nothing (pressure) boundary condition; notably, the optimal control problem is
well posed thanks to the tracking term even though the state problem with this boundary condition
need not be for large data. Related steady problems with directional do-nothing conditions were
analysed in \cite{Nogueira2025}. This is precisely the actuation used here,
and their work provides the functional-analytic justification of the formal derivation in
\cref{sec:adjoint}; it does not, however, involve scalar transport or numerical experiments. On the
computational side, the continuous adjoint of the incompressible Navier--Stokes equations for
internal flows has been developed extensively by Giannakoglou and co-workers; Papoutsis-Kiachagias
and Giannakoglou \cite{Papoutsis2016} review the method and its industrial applications. In such solvers the adjoint transpose-convection term
$(\grad\vu)^{\mathsf T}\vw$ is known to cause convergence difficulties and is often damped in a
controlled way or omitted \cite{Skamagkis2021}; we quantify the consequences of such a
simplification for the present problem.

\paragraph{Adjoint methods for scalar transport}
Adjoint and optimal-control methods for passive scalars have mostly been applied to mixing, i.e.\ to
the homogenisation of a scalar in the bulk
\cite{Mathew2007,Liu2008,Cortelezzi2008,Lin2011,EgglSchmid2020}, including boundary control of the
mixing flow \cite{HuWu2018}. The work closest to ours in
methodology is that of Foures et al.\ \cite{Foures2014}, who used nonlinear direct--adjoint
looping with the coupled Navier--Stokes and convection--diffusion equations to find the initial
finite-amplitude perturbations of plane Poiseuille flow that optimally mix a scalar at finite
P\'eclet number, and also demonstrated mixing optimisation by prescribed streamwise boundary
velocities. As in most of these studies, the objective concerns the scalar field inside the
domain. An adjoint framework for time-dependent
advection--diffusion control in drug delivery has also been presented recently
\cite{Mirzaiyan2025}. In the dosing problem, by contrast, the controlled quantity is the scalar
flux through an outlet, and the control acts on the scalar only indirectly, through a boundary
condition of the flow; the adjoint flow and scalar problems are therefore coupled in both
directions.

\paragraph{Consistency of adjoint gradients}
The adjoint equations may be derived at the continuous level and discretised afterwards
(optimise-then-discretise), or derived directly from the discrete equations
(discretise-then-optimise) \cite{NadarajahJameson2000,Hinze2009}; both approaches were compared
for unsteady flow control in \cite{Carnarius2013}. Only the second approach gives
the exact gradient of the discrete objective. Burkardt et al.\ \cite{Burkardt2002} showed on flow
examples that the resulting inconsistency is not merely a matter of accuracy: inconsistent
gradients can stall the optimisation or lead to spurious minima, and objectives that are
insensitive to some components of the control aggravate the problem. Since the dosing objective is
of exactly this kind, we quantify the consistency of both approaches with the Taylor test
\cite{Farrell2013} and by direct comparison of the gradients.

\paragraph{Ill-posedness and regularisation}
Reconstructing a boundary control from a diffused response is a typical ill-posed inverse problem,
analogous to inverse heat-conduction problems \cite{Alifanov1994}. The theory of regularisation
of such problems is summarised in the monograph of Engl, Hanke and Neubauer \cite{Engl1996}, which
we follow in two respects: the choice of the regularisation weight by the discrepancy principle,
i.e.\ from the known noise level, and the interpretation of iterative optimisation without
regularisation, in which the number of iterations itself acts as a regularisation parameter
(semi-convergence; see also \cite{Hansen2010}). Quadratic penalties on the control or its
derivative suppress oscillations but also smear genuine jumps. The total-variation penalty of
Rudin, Osher and Fatemi \cite{Rudin1992}, introduced for image denoising, preserves jumps and
favours piecewise-constant signals, which makes it particularly natural for switching actuators
such as valves.

\subsection{Contribution of the present study}\label{sec:objectives}

The present study computes, to our knowledge for the first time, the pressure history that
produces a prescribed dosing history from the full unsteady flow and transport equations of a
device, for an H-shaped microchannel with a single pressure actuator. Beyond computing the controls, we ask which of their features are dictated by the
transport in the device and which merely reflect the ill-posedness of the inverse problem or the
numerical method. The main contributions are:
\begin{enumerate}
  \item a physical explanation of what the dosing flux reveals about the control: we identify two
  mechanisms by which the pressure acts on the flux, a direct one through the flow rate and a
  delayed one through the diverted scalar, and show by a singular value analysis of the
  control-to-flux map how they determine which features of a control are observable and,
  consequently, which features of computed optimal controls are physical;
  \item the physical limits of pressure-driven dosing: the wash-out of the scalar already diverted
  to the measured outlet, and the mechanism by which suction at the control outlet removes this
  limit;
  \item the robustness of the optimal controls to an imperfect actuator, including a simple
  estimate of the cost of a timing error that holds for all controls fitting the data, and the
  choice of regularisation and of realisable (piecewise-constant) parametrisations that make the
  controls both accurate for noisy data and robust;
  \item a verified computational basis for these conclusions: the exact discrete adjoint of
  semi-implicit backward Euler and BDF2 schemes, a quantitative comparison with the continuous
  adjoint, including the effect of the often omitted transpose-convection term, and a study of
  mesh and time-step convergence.
\end{enumerate}
The configuration follows the doctoral thesis of the first author \cite{Gorecki2017}, in which
pressure histories were reconstructed with the continuous adjoint and found to be markedly
oscillatory, while the corresponding dosing histories were practically indistinguishable from the
targets. The present study corrects the continuous adjoint formulation, replaces the uniform inflow
profile by a parabolic one, and explains the origin of those oscillations.

\subsection{Structure of the paper}\label{sec:structure}

\Cref{sec:model} describes the geometry, the governing equations, the dosing objective with its
regularised variants, and the test cases. \Cref{sec:adjoint} presents the continuous adjoint
problem and the sensitivity formula, and discusses the structure of the adjoint system; the
complete derivation is given in \appref{app:adjoint}. \Cref{sec:numerics} describes the finite
element discretisation, the two time-stepping schemes and the corresponding discrete adjoint, the
optimisation algorithms and the parametrisations of the control, and reports the verification of
the gradients and the convergence of the discretisation. \Cref{sec:results} presents the results:
the reconstruction of manufactured controls and its interpretation by a singular value analysis of
the control-to-flux map, which shows which features of a control are observable in the dosing
flux (\cref{sec:svd}); the effect of regularisation for noise-free and noisy data; the limits of
attainable dosing; the optimisation of realisable controls; and the robustness of the optimal
controls to actuator imperfections (\cref{sec:robustness}).
\Cref{sec:conclusions} summarises the conclusions.

%% file: sec_model.tex
\section{Problem formulation}\label{sec:model}

\subsection{Geometry and governing equations}

\begin{figure}[tbp]
  \centering
  \includegraphics[width=\textwidth]{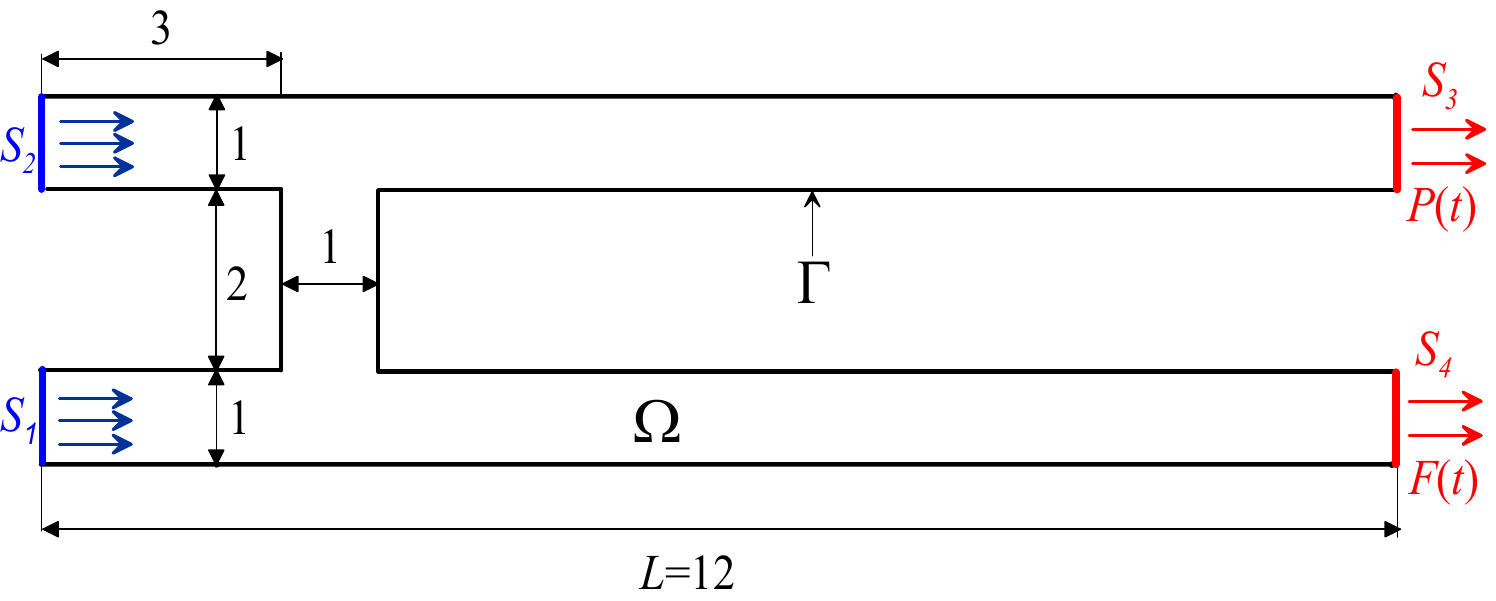}
  \caption{Geometry of the H-shaped duct (not to scale; all lengths scaled by the channel width $H$). Fully
  developed (Poiseuille) inflow of unit mean velocity enters through $\Sone$ (scalar $\theta=0$) and $\Stwo$ ($\theta=1$). The
  pressure $P(t)$ prescribed at the top outlet $\Sthree$ is the control; the scalar flux $\Fl(t)$
  through the bottom outlet $\Sfour$ is the controlled quantity. The remaining boundary $\Gamma$
  consists of no-slip, impermeable walls.}
  \label{fig:geometry}
\end{figure}

We consider the two-dimensional H-shaped duct sketched in \cref{fig:geometry}, the configuration
introduced in \cite{Gorecki2017}. All quantities are non-dimensional, with the channel width $H$
and the inlet velocity $U$ as reference scales; time is thus measured in convective units $H/U$. Two parallel channels of unit width and length
$L=12$ occupy $0<y<1$ and $3<y<4$ and are connected by a vertical channel of unit width located
at $3<x<4$. The boundary $\partial\Om$ consists of two inlets $\Sone$ (bottom) and $\Stwo$ (top)
at $x=0$, two outlets $\Sthree$ (top) and $\Sfour$ (bottom) at $x=L$, and the remaining solid walls
$\Gamma$.

The flow is governed by the incompressible Navier--Stokes equations
\begin{equation}\label{eq:ns}
  \pd{\vu}{t} + (\grad\vu)\vu = -\grad p + \nu\Lap\vu, \qquad \dive\vu = 0
  \qquad \text{in } \Om\times(0,T),
\end{equation}
where $\grad\vu$ is the velocity field gradient, i.e.\ $(\grad\vu)_{ij}=\partial u_i/\partial x_j$,
and $(\grad\vu)\vu$ is the convective acceleration. With this convention, the linearisation and
transposition of the convective term lead directly to the term
$(\grad\vu)^{\mathsf T}\vw$ in the adjoint equations of \cref{sec:adjoint}. The boundary conditions are
\begin{equation}\label{eq:ns-bc}
  \begin{gathered}
  \vu = \vu_1 \ \text{on } \Sone,\qquad
  \vu = \vu_2 \ \text{on } \Stwo,\qquad
  \vu = \bm{0} \ \text{on } \Gamma,\\
  p\vn - \nu\dn{\vu} =
  \begin{cases} P(t)\,\vn & \text{on } \Sthree,\\ \bm{0} & \text{on } \Sfour. \end{cases}
  \end{gathered}
\end{equation}
The outflow conditions are of the ``do-nothing'' type \cite{Heywood1996}; the function $P(t)$ can be
interpreted as the mean (kinematic) pressure imposed at $\Sthree$ relative to $\Sfour$ and is the
control variable. Raising $P$ diverts part of the fluid from the top channel through the connector
into the bottom channel, and thereby changes the amount of scalar leaving through $\Sfour$.

The passive scalar $\theta$ (e.g.\ the concentration of a dosed substance) obeys the
convection--diffusion equation
\begin{equation}\label{eq:scalar}
  \pd{\theta}{t} + \vu\cdot\grad\theta = D\Lap\theta \qquad \text{in } \Om\times(0,T),
\end{equation}
written here in the advective form, equivalent to the conservative one for $\dive\vu=0$, with
\begin{equation}\label{eq:scalar-bc}
  \theta = \theta_1 \ \text{on } \Sone,\qquad
  \theta = \theta_2 \ \text{on } \Stwo,\qquad
  \dn{\theta} = 0 \ \text{on } \Gamma\cup\Sthree\cup\Sfour .
\end{equation}
The system \eqref{eq:ns}--\eqref{eq:scalar-bc} is completed by the initial conditions
$\vu(\cdot,0)=\vu_0$, $\theta(\cdot,0)=\theta_0$. The coupling is one-way: the flow transports the
scalar, while the scalar does not affect the flow.

The fluid enters both inlets with the fully developed (Poiseuille) profile of unit mean velocity,
$\vu_1=\vu_2=\bigl(6\xi(1-\xi),0\bigr)$, where $\xi\in[0,1]$ is the local transverse coordinate of
the inlet, and $\theta_1=0$, $\theta_2=1$. The remaining parameters follow \cite{Gorecki2017}:
$\nu=0.02$ and $D=0.05$, i.e.\ the Reynolds and P\'eclet numbers based on the channel width and
the mean velocity are $\Re=UH/\nu=50$ and $\Pe=UH/D=20$. In \cite{Gorecki2017} a uniform inflow
$\vu=(1,0)$ was used. That profile is incompatible with the no-slip condition at the inlet
corners; in a conforming discretisation the corner nodes carry zero velocity, so that the discrete
inflow rate equals $1-h/3$ for quadratic elements and the computed flux $\Fl$ converges only at
first order in $h$. The development length at $\Re=50$ is about $2.5H$, so the two profiles
produce nearly the same flow past the connecting channel, but only the parabolic one admits a
clean mesh-convergence study (\cref{sec:verification}). The initial state is the steady flow
obtained for $P\equiv 0$, with $\theta_0=0$ in the interior. The time horizon is $T=100$.

\subsection{Optimal dosing problem}

The quantity to be controlled is the convective flux of the scalar through the bottom outlet,
\begin{equation}\label{eq:flux}
  \Fl(t) = \int_{\Sfour} (\vu\cdot\vn)\,\theta \ud S ,
\end{equation}
which we require to follow a prescribed dosing history $\Qd(t)$ (the diffusive flux through
$\Sfour$ vanishes by \eqref{eq:scalar-bc}). This leads to the tracking functional
\begin{equation}\label{eq:J}
  J(P) = \frac12\int_0^T \bigl(\Fl(t)-\Qd(t)\bigr)^2 \ud t ,
\end{equation}
to be minimised over controls satisfying the technological bounds
\begin{equation}\label{eq:bounds}
  \alpha \le P(t) \le \beta, \qquad t\in(0,T).
\end{equation}
Unless stated otherwise we use $\alpha=0$ and $\beta=8$; the effect of admitting sub-atmospheric
control pressures ($\alpha<0$) is examined in \cref{sec:attainability}.

The map $P\mapsto\Fl$ is smoothing: high-frequency components of $P$ are damped by viscous
momentum diffusion and, even more strongly, by scalar diffusion on the way to $\Sfour$. The
reconstruction of $P$ from $\Fl$ is therefore an ill-posed inverse problem
\cite{Engl1996,Alifanov1994}, and the minimisers of \eqref{eq:J} may contain oscillations that are
almost invisible in the response. To control this effect we also consider the regularised
functional
\begin{equation}\label{eq:Jreg}
  \Jt(P) = \frac{J(P)}{J_0} + \gamma\,\mathcal{R}(P), \qquad J_0 = J(0),
\end{equation}
with one of the penalty terms
\begin{equation}\label{eq:reg}
  \mathcal{R}_{L^2} = \frac12\int_0^T P^2\ud t,\quad
  \mathcal{R}_{H^1} = \frac12\int_0^T \dot P^2\ud t,\quad
  \mathcal{R}_{TV} = \int_0^T \sqrt{\dot P^2+\varepsilon^2}\ud t,
\end{equation}
where $\dot P=\dd P/\dd t$ and $\varepsilon$ is a small smoothing parameter of the total-variation
penalty \cite{Rudin1992}. The normalisation by $J_0$ makes the weight $\gamma$ comparable between
test cases. The $L^2$ term limits the amplitude of the control, the $H^1$ seminorm penalises its
rate of change, and the total variation favours piecewise-constant controls, i.e.\ the step-like
signals that are most natural for real actuators.

\subsection{Test cases}\label{sec:testcases}

\begin{figure}[tbp]
  \centering
  \includegraphics[width=\textwidth]{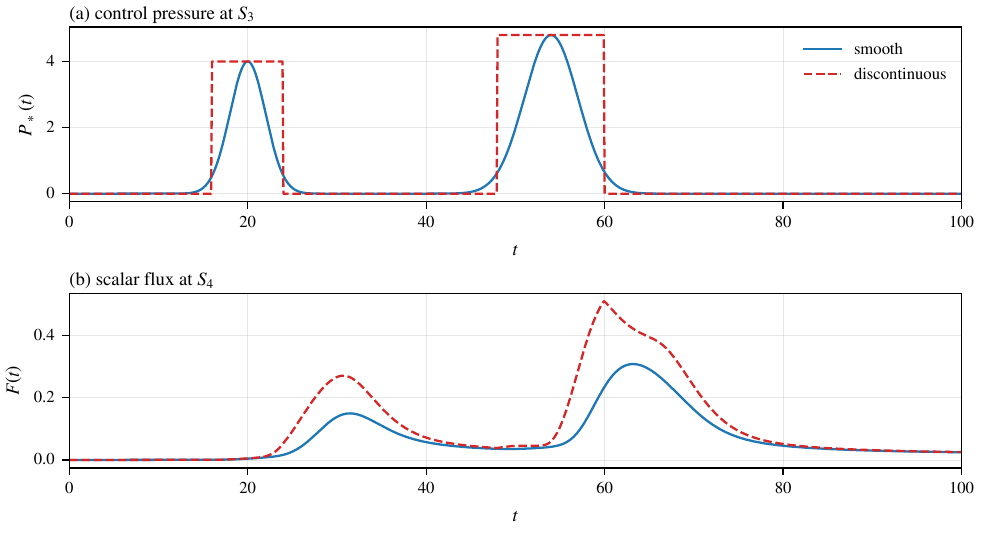}
  \caption{(a) Manufactured controls $\Pst(t)$: smooth (two Gaussian pulses) and discontinuous
  (two rectangular pulses). (b) The resulting scalar fluxes $\Fl(t)$ through $\Sfour$, used as
  dosing targets (BDF2, $\Delta t=0.1$, mesh $n=13$).}
  \label{fig:Pstar}
\end{figure}

Following \cite{Gorecki2017}, the method is first assessed with manufactured data: a control
$\Pst(t)$ is prescribed, the corresponding flux is computed and used as $\Qd$, and the
optimisation is started from $P\equiv0$ (on the coarse mesh) or from the coarse-mesh solution (at
the working resolution, \cref{sec:reconstruction}). Two controls are considered (\cref{fig:Pstar}): a smooth
one, composed of two Gaussian pulses,
\begin{equation}\label{eq:Psmooth}
  \Pst(t) = \sum_{i=1}^{2} A_i\exp\!\left(-\frac{(t-t_{0,i})^2}{2s_i^2}\right),
\end{equation}
with $A_1=4.0$, $t_{0,1}=20$, $s_1=2$ and $A_2=4.8$, $t_{0,2}=54$, $s_2=3$.
The discontinuous control consists of two rectangular pulses of the same heights:
$\Pst=4.0$ for $16\le t<24$ and $\Pst=4.8$ for $48\le t<60$.
In addition, an unattainable target is studied: the uncontrolled response $\Fl_0(t)$ (for
$P\equiv0$) augmented by two trapezoidal dosing pulses of heights $0.10$ and $0.25$ on
$t\in[25,45]$ and $[60,80]$ with ramps of duration 4. No admissible control reproduces this
target exactly, which exposes the physical limits of the dosing strategy.

\subsection{Dosing mechanism}\label{sec:mechanism}

\begin{figure}[tbp]
  \centering
  \includegraphics[width=\textwidth]{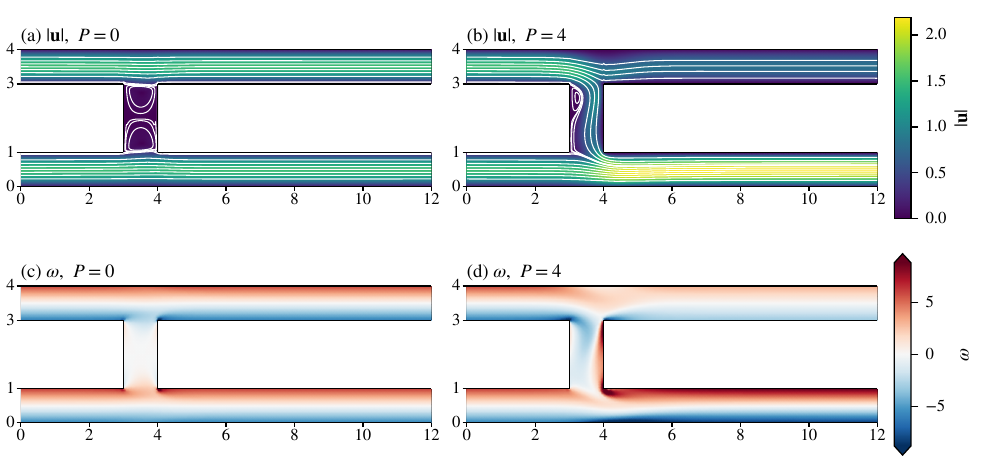}
  \caption{Flow states of the H-shaped mixer (working mesh $n=13$): (a,b) velocity magnitude with
  streamlines (isolines of the stream function) and (c,d) vorticity $\omega=\partial_x u_y-\partial_y u_x$, without control
  ($P=0$, $t=12$) and at the end of the first pulse of the discontinuous control ($P=4$,
  $t=23.9$).}
  \label{fig:flowstates}
\end{figure}

\begin{figure}[tbp]
  \centering
  \includegraphics[width=\textwidth]{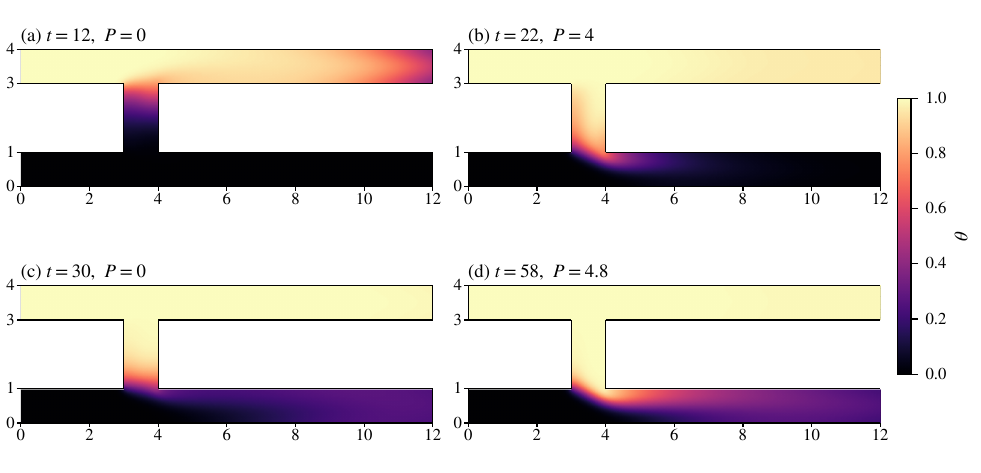}
  \caption{Scalar concentration $\theta$ for the discontinuous control $\Pst$ (working mesh):
  (a) before the first pulse, (b) close to its end, (c) at the maximum of the flux through
  $\Sfour$ after the pulse, (d) during the second pulse.}
  \label{fig:scalar}
\end{figure}

The way the outlet pressure controls the dosing is illustrated in \cref{fig:flowstates,fig:scalar}
for the discontinuous control. Without control ($P=0$, \cref{fig:flowstates}(a,c)) the flow is
symmetric: both channels carry the unit inflow to their outlets and the fluid in the connecting
channel is trapped in two counter-rotating recirculation cells, so that the two streams are only
weakly coupled by diffusion. An excess pressure at $\Sthree$ diverts part of the upper stream
through the connecting channel into the lower one, leaving only a small recirculation zone at the
upstream wall of the connecting channel (\cref{fig:flowstates}(b,d)); for $P=4$ the
flow rate through $\Sfour$ rises from 1 to about 1.44. The outlet flow rates respond to a change
of $P$ without delay, but not instantaneously: owing to the inertia of the fluid in the channels
the response is smoothed with a time constant of about 2.5.

The scalar follows with a transport delay (\cref{fig:scalar}). Before the first pulse
(\cref{fig:scalar}(a)) the lower channel is practically free of scalar: only a weak diffusive
leakage through the recirculation cells reaches $\Sfour$, and the flux stays below $10^{-3}$ of its
maximum. During the pulse a tongue of scalar enters the lower channel along its upper wall
(\cref{fig:scalar}(b)). Its leading edge reaches $\Sfour$ about four time units after the control
has been switched on ($\Fl$ exceeds 1\% of its maximum at $t\approx20$ and 10\% at the end of the
pulse, $t=24$), but the bulk of it arrives only after the control has been switched off: the flux
peaks at $t\approx30$, when the connecting channel is again closed by the recirculation
(\cref{fig:scalar}(c)). The scalar then stored in the connecting channel is released only slowly.
During the longer second pulse a quasi-steady stream of scalar is established
(\cref{fig:scalar}(d)).

The control therefore acts on the flux in two ways. A change of $P$ changes the flow rate through
$\Sfour$, and hence the flux, after the short response time of the flow, but only in proportion to
the concentration of scalar already present at $\Sfour$; we call this the \emph{direct} effect.
A change of $P$ also changes the amount of scalar diverted through the connecting channel, which
reaches $\Sfour$ only after a transport time of several units and dispersed by diffusion; we call
this the \emph{delayed} effect. Before the scalar arrives at $\Sfour$ only the delayed effect is
present. This distinction, together with the dosing that continues after the control has been
switched off, governs much of what follows.

%% file: sec_adjoint.tex
\section{Adjoint formulation}\label{sec:adjoint}

The control space is large (in the computations below $P$ is represented by $N=500$ or $1000$
values in time), so the gradient of \eqref{eq:J} is evaluated with the adjoint method
\cite{GilesPierce2000,Gunzburger2003,Hinze2009}. We use the formal Lagrangian approach with the
constraints in strong form, as is customary in the continuous-adjoint literature for flows
\cite{GilesPierce2000,Othmer2008}, since it yields the adjoint equations together with explicit
boundary conditions. Collecting the state in $y=(\vu,p,\theta)$ and the multipliers in
$z=(\vw,q,\eta,\bm{\mu})$, we define
\begin{equation}\label{eq:lagrangian}
  \begin{split}
  \mathcal{L}(y,P,z) = J
  &+ \int_0^T\!\!\int_\Om \bigl(\partial_t\vu + (\grad\vu)\vu + \grad p - \nu\Lap\vu\bigr)\cdot\vw \ud\Om\ud t\\
  &- \int_0^T\!\!\int_\Om (\dive\vu)\,q \ud\Om\ud t \\
  &+ \int_0^T\!\!\int_\Om \bigl(\partial_t\theta + \vu\cdot\grad\theta - D\Lap\theta\bigr)\eta \ud\Om\ud t\\
  &- \int_0^T\!\!\int_{\Sthree\cup\Sfour}\Bigl(p\vn - \nu\dn{\vu} - P\chi_3\vn\Bigr)\cdot\bm{\mu}\ud S\ud t ,
  \end{split}
\end{equation}
where $\chi_3$ is the indicator of $\Sthree$. The adjoint velocity $\vw$, adjoint pressure $q$ and
adjoint scalar $\eta$ correspond to the field equations, and $\bm{\mu}$ to the outflow conditions in
\eqref{eq:ns-bc}, which contain the control. The remaining boundary and initial conditions, which do
not involve $P$, are built into the admissible states. The first-order optimality (KKT) system
consists of three stationarity conditions:
\begin{equation}\label{eq:kkt}
  \mathcal{L}_z(y,P,z)[\tilde z] = 0\ \ \forall\tilde z,\quad
  \mathcal{L}_y(y,P,z)[\tilde y] = 0\ \ \forall\tilde y,\quad
  \nabla_{\!P}J = \mathcal{L}_P(y,P,z),
\end{equation}
where subscripts denote directional (G\^ateaux) derivatives and $\tilde y=(\tilde\vu,\tilde
p,\tilde\theta)$ ranges over directions compatible with the homogeneous constraints of the
admissible states. The first condition reproduces the state problem
\eqref{eq:ns}--\eqref{eq:scalar-bc}; the second is the adjoint problem stated below; the third gives
the gradient. The derivation is formal, i.e.\ existence and regularity of the multipliers are
assumed \cite{Hinze2009}; its details are given in \appref{app:adjoint}. With the convention
$(\grad\vu)_{ij}=\partial u_i/\partial x_j$ we have
$\bigl((\grad\vu)^{\mathsf T}\vw\bigr)_j = \sum_i w_i\,\partial u_i/\partial x_j$, and we denote the
dosing error by
\begin{equation}\label{eq:R}
  r(t) = \Fl(t) - \Qd(t) .
\end{equation}

\paragraph{Adjoint scalar problem}
\begin{equation}\label{eq:adj-scalar}
  -\pd{\eta}{t} - \vu\cdot\grad\eta = D\Lap\eta \qquad \text{in } \Om\times(0,T),
\end{equation}
\begin{equation}\label{eq:adj-scalar-bc}
  \begin{gathered}
  \eta = 0 \ \text{on } \Sone\cup\Stwo,\qquad
  \dn{\eta} = 0 \ \text{on } \Gamma,\\
  D\dn{\eta} + (\vu\cdot\vn)\eta =
  \begin{cases} 0 & \text{on } \Sthree,\\ -r(t)\,(\vu\cdot\vn) & \text{on } \Sfour, \end{cases}
  \end{gathered}
\end{equation}
with the terminal condition $\eta(\cdot,T)=0$.

\paragraph{Adjoint flow problem}
\begin{equation}\label{eq:adj-flow}
  \begin{gathered}
  -\pd{\vw}{t} - (\grad\vw)\vu + (\grad\vu)^{\mathsf T}\vw - \nu\Lap\vw + \grad q
  + \eta\,\grad\theta = \bm{0},\\ \dive\vw = 0 \qquad\text{in } \Om\times(0,T),
  \end{gathered}
\end{equation}
\begin{equation}\label{eq:adj-flow-bc}
  \begin{gathered}
  \vw = \bm{0} \ \text{on } \Gamma\cup\Sone\cup\Stwo,\\
  (\vu\cdot\vn)\vw + \nu\dn{\vw} - q\vn =
  \begin{cases} \bm{0} & \text{on } \Sthree,\\ -r(t)\,\theta\,\vn & \text{on } \Sfour, \end{cases}
  \end{gathered}
\end{equation}
with $\vw(\cdot,T)=\bm{0}$.

\paragraph{Gradient}
With $(\vw,q,\eta)$ solving \eqref{eq:adj-scalar}--\eqref{eq:adj-flow-bc}, stationarity with
respect to the outflow traction gives $\bm{\mu}=\vw$ on $\Sthree\cup\Sfour$, and the last condition
in \eqref{eq:kkt} yields
\begin{equation}\label{eq:gradient}
  \nabla_{\!P}J(t) = \mathcal{L}_P = \int_{\Sthree}\vw\cdot\vn\ud S .
\end{equation}
The sensitivity is thus given by the normal adjoint velocity integrated over the \emph{controlled}
outlet $\Sthree$; the boundary $\Sfour$, where the objective is measured, enters only through the
inhomogeneous terms in \eqref{eq:adj-scalar-bc} and \eqref{eq:adj-flow-bc}.

Had the constraints been taken in weak form, the same procedure would have produced the adjoint
problem directly in weak form, with the boundary conditions \eqref{eq:adj-scalar-bc} and
\eqref{eq:adj-flow-bc} contained in the boundary integrals; this is the form that is discretised by
finite elements in \cref{sec:numerics}. For a Galerkin method the two routes therefore meet in
space: discretising the weak adjoint problem with the elements used for the state reproduces, up
to the treatment of the convective terms, the transpose of the discrete state operators. The
difference between the continuous and the discrete adjoint gradients reported in
\cref{sec:verification} originates mainly from the time discretisation, i.e.\ from the order in
which the semi-implicit time stepping and the differentiation are applied; accordingly, it
decreases in proportion to the time step (\cref{tab:gc-dt}).

\subsection{Structure of the adjoint problem}

Three properties of \eqref{eq:adj-scalar}--\eqref{eq:adj-flow-bc} shape the numerical procedure.
First, the adjoint problem is a terminal-value problem and is integrated backwards in time; it
requires the primal fields $\vu$ and $\theta$ at all time levels. Second, the one-way coupling of
the primal problem is reversed: the adjoint scalar $\eta$ does not depend on $\vw$, whereas the
adjoint flow is forced by the term $\eta\grad\theta$. Within each backward time step the adjoint
scalar is therefore solved first and the adjoint flow second. Third, the objective enters only
through boundary terms on $\Sfour$, proportional to the instantaneous dosing error $r(t)$.

The adjoint momentum equation contains the term $(\grad\vu)^{\mathsf T}\vw$, known as the adjoint
transpose convection (ATC). For a solenoidal $\vu$ the transport term $-(\grad\vw)\vu$ is
skew-symmetric and changes the adjoint energy $\frac12\|\vw\|^2$ only through boundary fluxes,
whereas the ATC term contributes $\vw\cdot\mathsf{S}\vw$, where $\mathsf{S}$ is the strain-rate
tensor. It may therefore amplify the adjoint locally, backwards in time, where the flow is
strongly compressive. For a smooth flow with bounded strain rate, Gronwall's inequality bounds
this amplification by the factor $\exp\bigl(\int_t^T\|\mathsf{S}\|_\infty\ud s\bigr)$, in addition to
the response to the forcing terms of the adjoint problem (the source $\eta\grad\theta$ and the
boundary terms proportional to $r$); on a finite horizon this is an amplification rather than an
instability. Sustained exponential growth is characteristic of chaotic flows, where it reflects
positive Lyapunov exponents and makes adjoint sensitivities of long-time averages unusable
\cite{Lea2000,Wang2014}. In the H-shaped duct this argument is only heuristic, because $\grad\vu$,
and with it $\mathsf{S}$, is unbounded at the four re-entrant corners of the connecting channel; the
ATC term remains integrable there, but an $L^\infty$ bound is not available. The
difficulties reported for continuous-adjoint solvers of steady flows \cite{Othmer2008,Papoutsis2016,Skamagkis2021}
stem mainly from an explicit treatment of ATC as a source term in regions of large velocity
gradients, and are often cured by damping this term at the expense of gradient consistency. In the
present setting ($\Re=50$) no growth of the adjoint was observed, and the discrete adjoint provides
a safeguard that does not rely on such estimates: it is stable whenever the linearised primal
scheme is (\cref{sec:discrete-adjoint}).

%% file: sec_numerics.tex
\section{Numerical method}\label{sec:numerics}

\subsection{Spatial discretisation}

\begin{figure}[tbp]
  \centering
  \includegraphics[width=\textwidth]{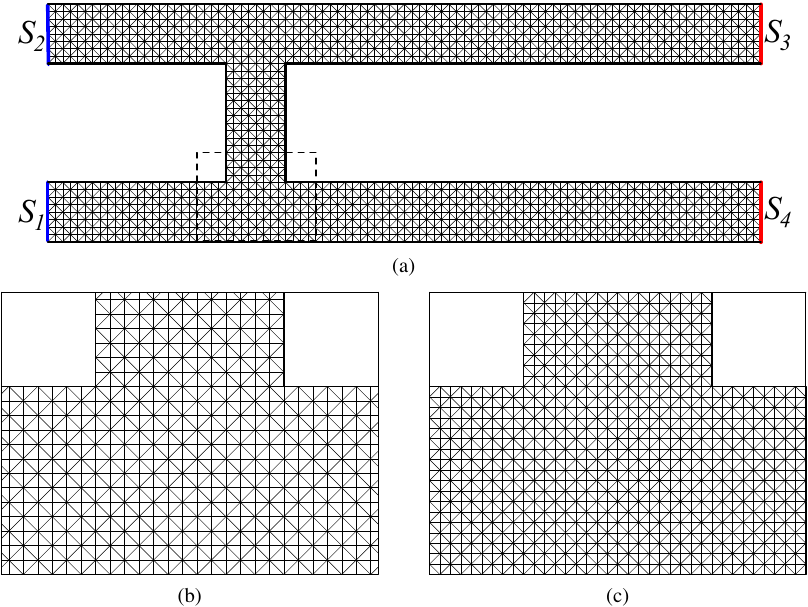}
  \caption{Computational meshes: (a) the whole domain with mesh $n=8$, used for parametric scans
  (inlets $\Sone$, $\Stwo$ in blue, outlets $\Sthree$, $\Sfour$ in red); (b,c) the region near the lower
  junction ($2.5\le x\le4.5$, $0\le y\le1.5$, dashed frame in (a)) for (b) the working mesh $n=13$
  and (c) the reference mesh $n=18$. Each triangle carries the Taylor--Hood $P_2/P_1$ element.}
  \label{fig:mesh}
\end{figure}

Equations \eqref{eq:ns}--\eqref{eq:scalar-bc} are discretised with the Galerkin finite element
method on a triangular mesh, using Taylor--Hood elements \cite{TaylorHood1973} (continuous
piecewise quadratic velocity, piecewise linear pressure) and piecewise quadratic elements for the
scalar. The weak form of the momentum equation reads: find $\vu$ satisfying the Dirichlet
conditions and $p$ such that
\begin{equation}\label{eq:weak-ns}
  \begin{gathered}
  (\partial_t\vu,\vv) + ((\grad\vu)\vu,\vv) + \nu(\grad\vu,\grad\vv) - (p,\dive\vv)\\
  + P(t)\int_{\Sthree}\vn\cdot\vv\ud S = 0,\qquad (\dive\vu,\phi) = 0
  \end{gathered}
\end{equation}
for all test functions $\vv$ vanishing on $\Gamma\cup\Sone\cup\Stwo$ and all $\phi$. The control
enters the left-hand side with a plus sign, consistently with \eqref{eq:ns-bc}.
The scalar equation is treated analogously, by the standard Galerkin method without
stabilisation: with $h=1/13$, $\Pe=20$ and velocities up to about 1.5, the local P\'eclet number
$|\vu|h/(2D)$ does not exceed about 1.2 (and is halved if the spacing of the quadratic nodes is
used), and no spurious oscillations were observed. The computed concentration stays within $[0,1]$
except for a transient overshoot of at most 2\% next to the inlet $\Stwo$ for $t<1$, caused by the
discontinuity between the inlet value $\theta=1$ and the scalar-free initial state. The meshes are structured, with uniform spacing $h=1/n$
and alternating diagonals; the working mesh $n=13$ (8788 elements, 18\,279 quadratic and 4746
linear nodes) is close to the mesh used in \cite{Gorecki2017} (8396 elements, 17\,401 and 4503
nodes). Together with the time step $\Delta t=0.1$ ($N=1000$) it defines the
\emph{working resolution}, at which all final computations are carried out; the verification in
\cref{sec:verification} shows that at this resolution the discretisation errors are well below the
effects discussed in \cref{sec:results}. The coarse mesh $n=8$ (3328 elements) is used for parametric scans and the fine
mesh $n=18$ (16\,848 elements) for reference solutions and for generating non-synthetic data
(\cref{fig:mesh}).

\subsection{Time discretisation}

The time interval is divided into $N$ steps of length $\Delta t=T/N$. Two semi-implicit schemes
are used. The first one, identical to that of \cite{Gorecki2017}, is the backward Euler method in
which the convecting velocity is taken from the previous time level (Oseen linearisation). The
second is the second-order backward differentiation formula (BDF2) with linear extrapolation of the
convecting velocity \cite{Karniadakis1991}. Both can be written as
\begin{gather}
  \begin{aligned}
  &M\bigl(a_0^k\,\bm{U}^k + a_1^k\,\bm{U}^{k-1} + a_2^k\,\bm{U}^{k-2}\bigr)
  + C(\bm{U}^{*k})\,\bm{U}^k + \nu K\bm{U}^k\\
  &\qquad + B^{\mathsf T}\bm{p}^k + P^k\bm{b} = \bm{0},\qquad B\bm{U}^k = \bm{0},
  \end{aligned} \label{eq:bdf-flow}\\
  M\bigl(a_0^k\,\bm{\Theta}^k + a_1^k\,\bm{\Theta}^{k-1} + a_2^k\,\bm{\Theta}^{k-2}\bigr)
  + C(\bm{U}^{k})\,\bm{\Theta}^k + D K\bm{\Theta}^k = \bm{0}, \label{eq:bdf-scalar}
\end{gather}
where $M$, $K$, $B$ and $C(\cdot)$ are the mass, stiffness, divergence and convection matrices,
$\bm{b}$ is the discrete counterpart of $\int_{\Sthree}\vn\cdot\vv\ud S$, and
$\bm{U}^{*k}=c_1^k\bm{U}^{k-1}+c_2^k\bm{U}^{k-2}$. For backward Euler
$(a_0,a_1,a_2)=(1,-1,0)/\Delta t$ and $(c_1,c_2)=(1,0)$; for BDF2
$(a_0,a_1,a_2)=(3/2,-2,1/2)/\Delta t$ and $(c_1,c_2)=(2,-1)$, with a backward Euler first step.
Each time step thus requires the solution of one linear Oseen problem and one linear
convection--diffusion problem. The control is represented by its values $P^k$ at the time levels,
and the objective is evaluated as $J=\tfrac12\Delta t\sum_k (\Fl^k-\Qd^k)^2$.

\subsection{Discrete adjoint}\label{sec:discrete-adjoint}

Two ways of obtaining the gradient are compared. In the \emph{continuous} (optimise-\hspace{0pt}then-\hspace{0pt}discretise)
approach, used in \cite{Gorecki2017}, the adjoint equations of \cref{sec:adjoint} are discretised
with the same scheme as the primal problem. The resulting gradient is consistent with the
discrete objective only up to the discretisation error
\cite{NadarajahJameson2000,CollisHeinkenschloss2002,Burkardt2002}. In the \emph{discrete}
(discretise-then-optimise) approach the adjoint is derived directly from
\eqref{eq:bdf-flow}--\eqref{eq:bdf-scalar}, which gives the exact gradient of the discrete
objective \cite{Hinze2009}. With the discrete Lagrange multipliers $\bm{\Lambda}^k$ (flow) and
$\bm{\Xi}^k$ (scalar), the backward recursion reads, for $k=N,\dots,1$,
\begin{gather}
  \begin{aligned}
  \bigl[a_0^k M + D K + C(\bm{U}^k)\bigr]^{\mathsf T}\bm{\Xi}^k
  &= -M\bigl(a_1^{k+1}\bm{\Xi}^{k+1} + a_2^{k+2}\bm{\Xi}^{k+2}\bigr)\\
  &\quad - \Delta t\,r^k\,\partial_{\bm{\Theta}}\Fl^k ,
  \end{aligned}\label{eq:dadj-scalar}\\
  \begin{aligned}
  \mathcal{A}_k^{\mathsf T}\bm{\Lambda}^k
  &= -\widetilde{M}\bigl(a_1^{k+1}\bm{\Lambda}^{k+1} + a_2^{k+2}\bm{\Lambda}^{k+2}\bigr)\\
  &\quad - \sum_{j=1}^{2} c_j^{k+j}\,\widehat{C}(\bm{U}^{k+j})^{\mathsf T}\bm{\Lambda}^{k+j}\\
  &\quad - E(\bm{\Theta}^k)^{\mathsf T}\bm{\Xi}^k - \Delta t\,r^k\,\partial_{\bm{U}}\Fl^k ,
  \end{aligned}\label{eq:dadj-flow}
\end{gather}
with $\bm{\Lambda}^{N+1}=\bm{\Lambda}^{N+2}=\bm{0}$, $\bm{\Xi}^{N+1}=\bm{\Xi}^{N+2}=\bm{0}$,
and the gradient $\partial J/\partial P^k = \bm{b}\cdot\bm{\Lambda}^k$. Here $\mathcal{A}_k$ is the
saddle-point matrix of \eqref{eq:bdf-flow}, $\widetilde{M}$ the velocity mass matrix,
$\widehat{C}(\bm{U})$ the matrix of $\delta\bm{U}\mapsto(\grad\bm{u})\delta\bm{u}$ and $E(\bm{\Theta})$
that of $\delta\bm{U}\mapsto\delta\bm{u}\cdot\grad\theta$. The structure of
\eqref{eq:dadj-scalar}--\eqref{eq:dadj-flow} mirrors the continuous adjoint: the transpose of the
convection matrix produces the operator $-(\grad\vw)\vu$ together with the outflow terms
$(\vu\cdot\vn)\vw$ and $(\vu\cdot\vn)\eta$ of \eqref{eq:adj-scalar-bc} and \eqref{eq:adj-flow-bc};
the term $\widehat{C}^{\mathsf T}\bm{\Lambda}$ is the discrete $(\grad\vu)^{\mathsf T}\vw$, which appears
explicitly with the primal and adjoint fields of the newer time levels; and $E^{\mathsf T}\bm{\Xi}$
is the coupling $\eta\grad\theta$. The two approaches differ only in the time levels at which the
convecting velocity and the transpose-convection term are evaluated. An important consequence of the discrete approach is that each step of
\eqref{eq:dadj-scalar}--\eqref{eq:dadj-flow} is the transpose of the corresponding step of the
tangent-linear (linearised primal) scheme. The adjoint propagator is thus the transpose of the
tangent-linear one and has the same singular values, so the discrete adjoint, including its ATC
term, is stable whenever the linearised primal scheme is. An independently discretised continuous
adjoint has no such guarantee.

The adjoint sweep requires the whole primal trajectory. For the problem sizes considered here it
fits in memory (about 0.5\,GB for $n=13$, $N=1000$), so checkpointing \cite{GriewankWalther2000}
is not needed.

\subsection{Linear solvers and optimisation}\label{sec:optimisation}

The Oseen and convection--diffusion systems change only through the convecting velocity. They
are solved with GMRES preconditioned by a sparse LU factorisation that is recomputed only when the
iteration count exceeds a threshold (typically every 20--50 steps). The stored factorisations
are reused, transposed, in the adjoint sweep. Relative residuals are reduced to $10^{-12}$, so
that the linear-solver error does not affect the gradient tests below.

The bound-constrained problem \eqref{eq:J}--\eqref{eq:bounds} (or \eqref{eq:Jreg}) is solved with
L-BFGS-B \cite{Byrd1995}, with the design variables scaled so that a unit step corresponds to an
$O(1)$ change of each $P^k$. For comparison with \cite{Gorecki2017} the method of moving
asymptotes \cite{Svanberg1987} from the NLopt library \cite{NLopt} is also used. Besides the full
time-discrete representation (one design variable per time step) we consider \emph{realisable}
parametrisations $P=\Phi\bm{z}$, piecewise constant (zero-order hold) or piecewise linear with
node spacing $T_s$, which model a digital actuator updated every $T_s$ time units; the gradient
with respect to $\bm{z}$ is $\Phi^{\mathsf T}\,\partial J/\partial\bm{P}$.

The solver, the adjoint, the optimisation driver and the scripts producing all figures with
results are implemented in Python 3.12 (NumPy 2.5, SciPy 1.18, Matplotlib 3.11, NLopt 2.11); the
linear systems are solved with the sparse direct solver SuperLU through SciPy. All plots are
generated directly from the computed data. At the working resolution one evaluation of the
objective and its gradient (forward and adjoint solution) takes about 7~min on a single core of a
laptop computer. The code and data are publicly available (see the Data availability statement).

\subsection{Verification}\label{sec:verification}

The verification proceeds in two steps: first the accuracy of the primal solution, i.e.\ of the
model on which all optimisation results rest, then the accuracy of the gradient. All tests use
the manufactured controls $\Pst$ of \cref{sec:testcases} and BDF2. Errors of the flux are measured in
$L^2(0,T)$ and $L^\infty(0,T)$, relative to the corresponding norm of the reference flux; the
peak value $\Fl_{\max}$, its time $t_{\max}$ and the dosed amount $\int_0^T\Fl\ud t$ are reported
as engineering quantities. Field errors are relative $L^2(\Omega)$ norms (and the $H^1$ seminorm
for $\vu$) at $t=20$, $54$ and $100$; the coarse-mesh solution is interpolated to the quadrature
points of the finer mesh.

\paragraph{Time-step convergence}
\Cref{tab:time-conv} compares solutions on mesh $n=13$ for $N=250,\dots,2000$ with the solution
for $N=4000$. For the smooth control BDF2 converges at its nominal second order, both for $\Fl$
and for the fields. For the discontinuous control the order is reduced to about one, because the
jumps of $\Pst$ are resolved only to within one time step. The higher orders observed between
$N=1000$ and $N=2000$ (2.32 and 1.54) are an artefact of the reference solution: for a method of
order $p=2$ an error of the reference four times smaller than that of the finest solution raises
the apparent order from 2 to exactly $\log_2 5\approx2.32$. At the working resolution $N=1000$
($\Delta t=0.1$) the relative error of $\Fl$ is $8\times10^{-4}$ (smooth) and $5\times10^{-3}$
(discontinuous); the grid convergence index \cite{Celik2008} of $\Fl_{\max}$ is $0.001\%$ and
$0.12\%$, respectively.

\begin{table}[tbp]
  \centering
  \caption{Time-step convergence on mesh $n=13$ (reference $N=4000$): relative errors of
  $\Fl$ for the smooth and discontinuous $\Pst$ and observed orders between consecutive $N$.}
  \label{tab:time-conv}
  \begin{tabular}{rcccc}
    \toprule
    $N$ ($\Delta t$) & smooth $\Pst$ & order & discontinuous $\Pst$ & order \\
    \midrule
    \multicolumn{5}{l}{\emph{relative error in $L^2(0,T)$}, $\|\Fl-\Fl_{\mathrm{ref}}\|_{L^2}/\|\Fl_{\mathrm{ref}}\|_{L^2}$} \\[2pt]
    250 (0.4)   & $1.3\cdot10^{-2}$ & --          & $2.2\cdot10^{-2}$ & --   \\
    500 (0.2)   & $3.3\cdot10^{-3}$ & 1.96        & $1.1\cdot10^{-2}$ & 0.98 \\
    1000 (0.1)  & $8.0\cdot10^{-4}$ & 2.06        & $5.1\cdot10^{-3}$ & 1.14 \\
    2000 (0.05) & $1.6\cdot10^{-4}$ & 2.32$^\ast$ & $1.8\cdot10^{-3}$ & 1.54$^\ast$ \\
    \midrule
    \multicolumn{5}{l}{\emph{relative error in $L^\infty(0,T)$}, $\|\Fl-\Fl_{\mathrm{ref}}\|_{L^\infty}/\|\Fl_{\mathrm{ref}}\|_{L^\infty}$} \\[2pt]
    250 (0.4)   & $1.8\cdot10^{-2}$ & --          & $2.6\cdot10^{-2}$ & --   \\
    500 (0.2)   & $4.9\cdot10^{-3}$ & 1.90        & $1.4\cdot10^{-2}$ & 0.86 \\
    1000 (0.1)  & $1.2\cdot10^{-3}$ & 2.04        & $6.7\cdot10^{-3}$ & 1.10 \\
    2000 (0.05) & $2.4\cdot10^{-4}$ & 2.31$^\ast$ & $2.3\cdot10^{-3}$ & 1.52$^\ast$ \\
    \bottomrule
  \end{tabular}

  \smallskip
  {\footnotesize $^\ast$Inflated by the error of the reference solution; see the text.}
\end{table}

\paragraph{Mesh convergence}
The meshes $n=8,12,18,26,36$ are compared in \cref{tab:mesh-conv}. They are all even, so that the
pattern of the alternating diagonals at the four re-entrant corners is the same on all of them;
the working mesh $n=13$ has the other pattern and is discussed separately below. All errors
relative to the reference decrease monotonically under refinement, the field errors by factors of 3 to 11 between $n=8$ and
$n=26$. A reliable order of convergence cannot, however, be extracted from these data. Since the
reference $n=36$ is not much finer than $n=26$, the errors relative to it must be interpreted with
the model $e(n)=C\,(h^p-h_{36}^p)$; applied to consecutive pairs of meshes, this model gives orders
decreasing from 1.4 to 0.8 for $\vu$ in $L^2$ and between 1.0 and 1.5 for $\theta$, whereas for
$|\vu|_{H^1}$ and $p$ the ratios of consecutive errors on the finer meshes are smaller than the
model admits for any $p>0$. The fields are thus still in a pre-asymptotic regime. This is not
unexpected for Taylor--Hood elements on a domain with re-entrant corners: at the four corners of
angle $3\pi/2$ the Stokes solution behaves as $r^{\lambda}$ with $\lambda\approx0.545$
\cite{Dauge1989}, so that on quasi-uniform meshes the asymptotic orders are limited to about
$\lambda$ in $H^1$ and for the pressure and to about $2\lambda$ in $L^2$, and the corner errors
dominate only on meshes finer than those used here. The orders in \cref{tab:mesh-conv} are
therefore indicative only, and we assess the discretisation primarily by its effect on the flux, the only quantity that enters the
optimisation.

The flux is far less sensitive to the mesh than the fields. Its error relative to $n=36$ decreases
under refinement as well, but its changes between consecutive meshes stay at the level of $3\times10^{-4}$ for $n\ge12$ and do not decrease monotonically, so
that a formal order or GCI cannot be given. To understand this behaviour we computed the steady
flow for $P=4$ on the meshes $n=8,13,18,26,36$: the flow rate through $\Sfour$ varies smoothly
and non-monotonically with $h$ (it first increases and then slowly decreases), and for $n\ge13$
its total variation is below $2\times10^{-4}$ in relative terms. We therefore quote the spread
instead of an extrapolated error: for $n\ge12$ the flux differs from that on the finest mesh by
at most $8.4\times10^{-4}$ in $L^2(0,T)$ and $\Fl_{\max}$ by at most $0.05\%$. The working mesh
$n=13$, despite its different corner pattern, falls within this spread: its flux differs from that
for $n=26$ by $8\times10^{-4}$ (smooth) and $5\times10^{-4}$ (discontinuous).

Two conclusions matter for the rest of the paper. First, at the working resolution the spatial
error of $\Fl$ is comparable with or smaller than the temporal one. Measured in the units of the
objective, i.e.\ as $\tfrac12\|\Fl-\Fl_{\mathrm{ref}}\|^2_{L^2}/J_0$, both are $10^{-6}$--$3\times10^{-5}$,
one and a half to three orders of magnitude below the noise level $\delta^2\approx9\times10^{-4}$ of
the data considered in \cref{sec:noise}; in terms of the flux itself the temporal error for the
discontinuous control ($5\times10^{-3}$) is half the relative noise amplitude. Second, the
discretisation errors affect the level of the flux by fractions of a per cent, but not its time
dependence: $t_{\max}$ is the same time level on all meshes. The features of the optimal controls
discussed below---timing of the pulses, their amplitudes and the oscillations of unregularised
solutions---are therefore not artefacts of the discretisation.

\begin{table}[tbp]
  \centering
  \caption{Mesh convergence at $N=1000$ (reference $n=36$): relative errors of the flux in
  $L^2(0,T)$ for the smooth and discontinuous $\Pst$ and of the fields in $L^2(\Omega)$ (for $\vu$ also
  the $H^1$ seminorm) for the smooth $\Pst$ at $t=54$, each
  normalised by the corresponding norm of the reference solution. Lower part: observed order between
  neighbouring meshes from the model $e(n)=C\,(h^p-h_{36}^p)$; a dash means that no $p>0$ is
  consistent with the data (see the text).}
  \label{tab:mesh-conv}
  \begin{tabular}{lcccc}
    \toprule
    & $n=8$ & $n=12$ & $n=18$ & $n=26$ \\
    \midrule
    \multicolumn{5}{l}{\emph{relative error}} \\[2pt]
    $\Fl$, smooth & $1.3\cdot10^{-3}$ & $8.4\cdot10^{-4}$ & $6.8\cdot10^{-4}$ & $3.2\cdot10^{-4}$ \\
    $\Fl$, discont. & $1.6\cdot10^{-3}$ & $6.4\cdot10^{-4}$ & $6.1\cdot10^{-4}$ & $2.9\cdot10^{-4}$ \\
    $\vu$, $L^2$ & $7.3\cdot10^{-3}$ & $3.7\cdot10^{-3}$ & $1.8\cdot10^{-3}$ & $7.2\cdot10^{-4}$ \\
    $\vu$, $H^1$ seminorm & $8.8\cdot10^{-2}$ & $6.3\cdot10^{-2}$ & $4.4\cdot10^{-2}$ & $2.7\cdot10^{-2}$ \\
    $p$, $L^2$ & $2.7\cdot10^{-3}$ & $1.6\cdot10^{-3}$ & $1.0\cdot10^{-3}$ & $5.5\cdot10^{-4}$ \\
    $\theta$, $L^2$ & $6.5\cdot10^{-4}$ & $3.2\cdot10^{-4}$ & $1.6\cdot10^{-4}$ & $6.1\cdot10^{-5}$ \\
    \midrule
    \multicolumn{5}{l}{\emph{observed order}} \\[2pt]
    & & $8\to12$ & $12\to18$ & $18\to26$ \\
    $\Fl$, smooth & & 0.53 & -- & 0.04 \\
    $\Fl$, discont. & & 2.06 & -- & -- \\
    $\vu$, $L^2$ & & 1.40 & 1.10 & 0.81 \\
    $\vu$, $H^1$ seminorm & & 0.10 & -- & -- \\
    $p$, $L^2$ & & 0.87 & 0.05 & -- \\
    $\theta$, $L^2$ & & 1.49 & 1.00 & 1.04 \\
    \bottomrule
  \end{tabular}
\end{table}

\paragraph{Gradient}
The discrete adjoint gradient $g_d$ is verified with the Taylor test \cite{Farrell2013}: for a
direction $\delta P$ the remainder $|J(P+\epsilon\,\delta P)-J(P)-\epsilon\,g_d\cdot\delta P|$ must
decrease as $\epsilon^2$. On a small test problem (mesh $n=8$, $T=40$, $N=100$, target generated by the smooth $\Pst$
compressed to $T=40$, $P=1+0.5\sin(2\pi t/15)$)
the observed order of the remainder is 2.00 for random, localised and constant directions and for
both time schemes, down to $\epsilon=10^{-4}$; $g_d$ is therefore exact up to round-off.

The continuous adjoint gradient $g_c$ cannot be assessed in the same way, because its deviation
from $g_d$ is comparable with the truncation error of finite differences. It is therefore compared
with $g_d$ directly, on the same test problem (with $P=1+0.5\sin(2\pi t/6)$) for several time
steps (\cref{tab:gc-dt}). The
norm of the difference decreases in proportion to $\Delta t$ for both schemes (the directional
differences decrease less regularly, as they also depend on cancellations): it is a consistency
error of the
time discretisation, which arises because the continuous adjoint evaluates the convecting velocity
and the transpose-convection term at other time levels than the transposed primal scheme. It is of first order even
for BDF2, for which it is six to nine times larger than for backward Euler, but at the working time
step it is below $10^{-3}$.

\begin{table}[tbp]
  \centering
  \caption{Difference between the continuous and the discrete adjoint gradients (mesh $n=8$,
  $T=40$, $P=1+0.5\sin(2\pi t/6)$) for several time steps: $\|g_c-g_d\|/\|g_d\|$ and the relative
  difference of directional derivatives $|(g_c-g_d)\cdot\delta P|/|g_d\cdot\delta P|$ for random,
  localised (Gaussian at $t=15$) and constant $\delta P$.}
  \label{tab:gc-dt}
  \begin{tabular}{lcccccc}
    \toprule
    scheme & $N$ & $\Delta t$ & $\|g_c-g_d\|/\|g_d\|$ & random & localised & constant \\
    \midrule
    BE   & 50  & 0.8 & $7.0\cdot10^{-4}$ & $7.0\cdot10^{-4}$ & $1.4\cdot10^{-4}$ & $1.6\cdot10^{-4}$ \\
         & 100 & 0.4 & $5.0\cdot10^{-4}$ & $6.7\cdot10^{-4}$ & $1.9\cdot10^{-4}$ & $9.4\cdot10^{-5}$ \\
         & 200 & 0.2 & $3.0\cdot10^{-4}$ & $3.0\cdot10^{-4}$ & $1.4\cdot10^{-4}$ & $5.8\cdot10^{-5}$ \\
         & 400 & 0.1 & $1.6\cdot10^{-4}$ & $7.6\cdot10^{-5}$ & $8.0\cdot10^{-5}$ & $3.4\cdot10^{-5}$ \\
    \midrule
    BDF2 & 50  & 0.8 & $6.6\cdot10^{-3}$ & $6.1\cdot10^{-3}$ & $3.0\cdot10^{-4}$ & $8.9\cdot10^{-5}$ \\
         & 100 & 0.4 & $3.5\cdot10^{-3}$ & $6.2\cdot10^{-3}$ & $9.6\cdot10^{-4}$ & $6.0\cdot10^{-5}$ \\
         & 200 & 0.2 & $1.8\cdot10^{-3}$ & $1.5\cdot10^{-3}$ & $6.4\cdot10^{-4}$ & $5.6\cdot10^{-5}$ \\
         & 400 & 0.1 & $9.1\cdot10^{-4}$ & $8.4\cdot10^{-4}$ & $3.3\cdot10^{-4}$ & $3.2\cdot10^{-5}$ \\
    \bottomrule
  \end{tabular}
\end{table}

\Cref{tab:gradient} compares the gradients at the working resolution, again with $g_d$ as the
reference; directional derivatives are checked against central differences. The continuous adjoint
differs from $g_d$ by less than $0.1\%$. Omitting the ATC term $(\grad\vu)^{\mathsf T}\vw$, a
simplification encountered in practice, changes the gradient by 8\% and directional derivatives by
up to 12\%, although the angle between the gradients is only about $1.6^\circ$. Without this term
the continuous and the discrete adjoints give practically the same, incorrect gradient: the term
is about a hundred times more important than the distinction between the two approaches.

\begin{table}[tbp]
  \centering
  \caption{Gradient accuracy at the working resolution ($n=13$, BDF2, $N=1000$, smooth target,
  $P(t)=1+0.5\sin(2\pi t/15)$). Reference: discrete-adjoint gradient $g_d$; directional
  derivatives compared with central differences ($\epsilon=10^{-4}$).}
  \label{tab:gradient}
  \small\setlength{\tabcolsep}{4pt}
  \begin{tabular}{llcccc}
    \toprule
    adjoint & ATC & $\|g-g_d\|/\|g_d\|$ & angle & \multicolumn{2}{c}{error of dir.\ derivative} \\
            &          &                     &       & random & descent \\
    \midrule
    discrete   & yes & --                 & --              & $1.3\cdot10^{-10}$ & $6.8\cdot10^{-10}$ \\
    discrete   & no  & $7.9\cdot10^{-2}$ & $1.6^\circ$     & $1.2\cdot10^{-1}$  & $7.3\cdot10^{-2}$ \\
    continuous & yes & $8.4\cdot10^{-4}$ & $<0.1^\circ$    & $7.0\cdot10^{-4}$  & $2.1\cdot10^{-4}$ \\
    continuous & no  & $7.9\cdot10^{-2}$ & $1.6^\circ$     & $1.2\cdot10^{-1}$  & $7.3\cdot10^{-2}$ \\
    \bottomrule
  \end{tabular}
\end{table}

%% file: sec_results.tex
\section{Results}\label{sec:results}

The results are presented in the order in which they answer the guiding question of the paper.
\Cref{sec:reconstruction} shows how accurately the manufactured controls are recovered from exact
data, and \cref{sec:svd} explains, by a singular value analysis of the control-to-flux map, which
features of a control can be recovered at all. \Cref{sec:regularisation,sec:noise} examine
regularisation for exact and noisy data, \cref{sec:attainability} the physical limits of dosing,
\cref{sec:realisable} the optimisation in spaces of realisable controls, and \cref{sec:robustness}
the robustness of the controls to an imperfect actuator.

Besides the relative error $\|P-\Pst\|/\|\Pst\|$ in $L^2(0,T)$, two measures are used for the
discontinuous control, whose switching instants $t_j=16$, 24, 48, 60 and jumps $\Delta P_j$
($\pm4$, $\pm4.8$) are known. The $L^2$ norm is a severe measure for such a control, since a
slightly smeared edge produces a large pointwise error over a few time steps. The \emph{equivalent
edge shift}
\begin{equation}\label{eq:edgeshift}
  \delta_j=(\Delta P_j)^{-1}\int_{t_j-3}^{t_j+3}\bigl(P^{\mathrm{step}}_j-P\bigr)\ud t ,
\end{equation}
where $P^{\mathrm{step}}_j$ is the ideal jump of height $\Delta P_j$ at $t_j$, measures where the
switching occurs on average and is insensitive to oscillations about the edge; the \emph{plateau
error} is the relative $L^2$ error outside the intervals $|t-t_j|<1$.

\subsection{Reconstruction of manufactured controls}\label{sec:reconstruction}

We first ask how well the manufactured controls $\Pst$ can be recovered when the target is exactly
attainable, i.e.\ when $\Qd$ is generated by the discrete model itself, at the working resolution
($n=13$, $N=1000$) and without regularisation. Four optimisation variants are compared: L-BFGS-B
\cite{Byrd1995} and MMA \cite{Svanberg1987}, each driven by the discrete and by the continuous
adjoint gradient. All runs start from the solution obtained on the coarse mesh $n=8$, which in turn
was started from $P\equiv0$. The runs are stopped when the objective decreases by less than 0.1\%
over 15 evaluations, or after 150 iterations (L-BFGS-B) or 150 evaluations (MMA). Every L-BFGS-B
iteration required about one evaluation of the objective and its gradient. The L-BFGS-B runs for
the smooth target were interrupted once and resumed from a checkpoint, with the loss of the
quasi-Newton memory, so that they used about 230 evaluations in total.

\begin{table}[tbp]
  \centering
  \caption{Reconstruction of the manufactured controls from exact data at the working resolution
  ($n=13$, $N=1000$, no regularisation): residual, relative control error $\|P-\Pst\|/\|\Pst\|$ and, for the
  discontinuous control, plateau error and largest edge shift.}
  \label{tab:reconstruction}
  \small\setlength{\tabcolsep}{5pt}
  \begin{tabular}{llcccc}
    \toprule
    optimiser & adjoint & $J/J_0$ & control error & plateau error & $\max_j|\delta_j|$ \\
    \midrule
    \multicolumn{6}{l}{\emph{smooth target}} \\
    L-BFGS-B & discrete   & $8.4\cdot10^{-10}$ & 1.3\% & -- & -- \\
             & continuous & $8.1\cdot10^{-10}$ & 1.3\% & -- & -- \\
    MMA      & discrete   & $1.3\cdot10^{-8}$  & 1.9\% & -- & -- \\
             & continuous & $1.3\cdot10^{-8}$  & 1.9\% & -- & -- \\
    \multicolumn{6}{l}{\emph{discontinuous target}} \\
    L-BFGS-B & discrete   & $6.0\cdot10^{-8}$  & 11.1\% & 3.8\% & \multirow{2}{*}{0.05} \\
             & continuous & $6.2\cdot10^{-8}$  & 11.2\% & 3.5\% & \\
    MMA      & discrete   & $8.5\cdot10^{-7}$  & 14.3\% & 4.7\% & \multirow{2}{*}{0.02} \\
             & continuous & $9.0\cdot10^{-7}$  & 14.4\% & 4.8\% & \\
    \bottomrule
  \end{tabular}
\end{table}

\begin{figure}[tbp]
  \centering
  \includegraphics[width=\textwidth]{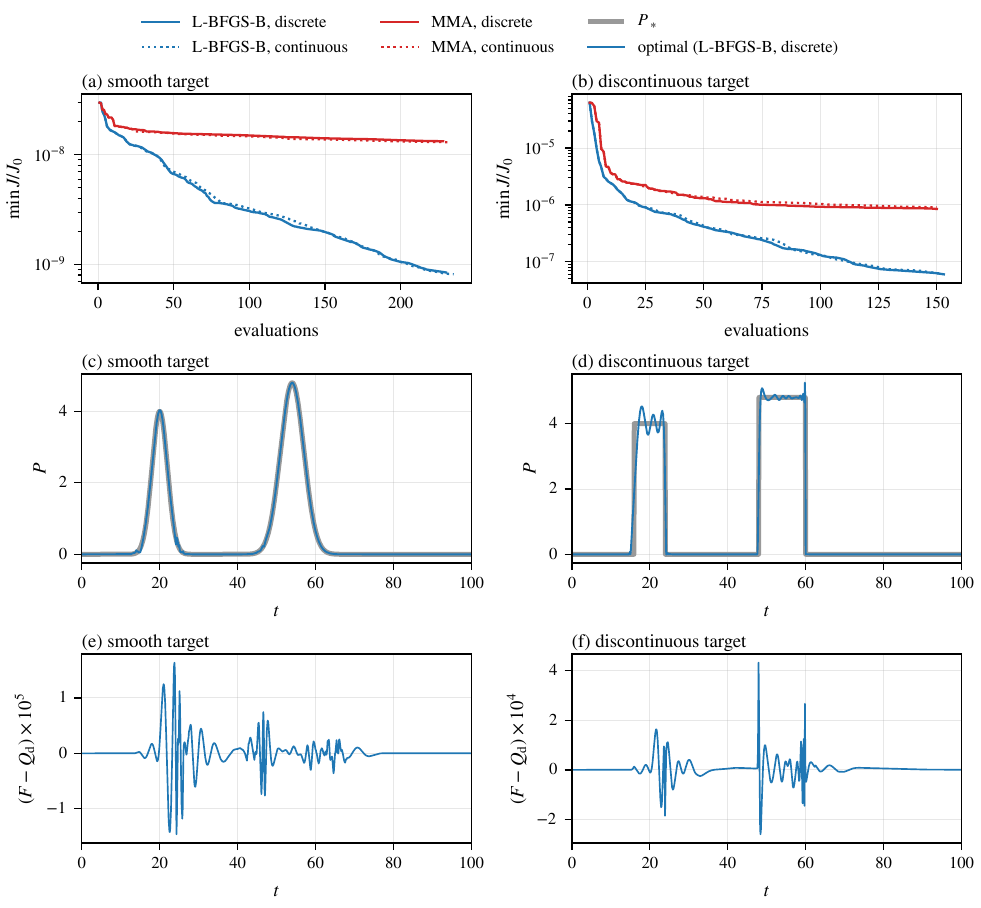}
  \caption{Reconstruction of the manufactured controls without regularisation ($n=13$, $N=1000$):
  smooth (left) and discontinuous (right) control. (a,b) Convergence of the objective for L-BFGS-B
  and MMA with the discrete and continuous adjoint gradients; (c,d) reconstructed control
  (L-BFGS-B, discrete adjoint) and $\Pst$; (e,f) residual $\Fl-\Qd$.}
  \label{fig:reconstruction}
\end{figure}

All variants reduce the objective by seven to nine orders of magnitude and none of them stalled:
all were stopped by the iteration or evaluation limit with the objective still decreasing slowly
(\cref{fig:reconstruction}(a,b) and \cref{tab:reconstruction}). The gradient error of the
continuous adjoint, below $10^{-3}$ at the working resolution (\cref{sec:verification}), is
irrelevant at this level of the residual: the two gradients give practically identical convergence
histories and controls, and the difference between the optimisers is much larger than the
difference between the gradients. An inconsistent gradient can stall the optimiser or drive it to a
spurious minimum \cite{Burkardt2002}; here this would happen, if at all, only at residuals far below
those of practical interest. For comparison, \cite{Gorecki2017} reported $J/J_0\approx8\times10^{-4}$
and $3\times10^{-4}$ for the two targets, obtained with the continuous adjoint and a uniform inflow
profile.

The reconstructed smooth controls (\cref{fig:reconstruction}(c)) are indistinguishable from $\Pst$
at the scale of the figure; the relative error is 1.3\% for L-BFGS-B and 1.9\% for MMA. A residual
of order $10^{-9}$ thus still leaves a control error of order $10^{-2}$, which is a direct
manifestation of the ill-conditioning analysed in \cref{sec:svd}. The error is not distributed
uniformly: 97\% of it lies in the first pulse ($13<t<30$), while the second pulse is recovered
almost exactly. Before $t\approx13$ the error is negligible, but this is not a sign that the
control is well determined there. $\Pst$ is practically zero in this period ($\Pst<0.01$), the
optimisation starts from $P\equiv0$, and, as shown in \cref{sec:svd}, the gradient has almost no
component that could move the iterate away from it; for the discontinuous control the active bound
$P\ge0$ in addition keeps $P$ exactly at zero.

For the discontinuous control (\cref{fig:reconstruction}(d)) the relative error is 11.1\%, but in
the measures defined above the reconstruction is very good: the edge shifts are $|\delta_j|\le0.05$,
i.e.\ at most half a time step, and the plateau error is 3.8\%. The error is concentrated at the
switching instants (91\% within $|t-t_j|<1$), mainly at the rising edges: the intervals
$|t-t_j|<3$ contain 58\% of the squared error at the first rising edge ($t=16$), 23\% at the second
($t=48$), and 16\% and 1\% at the falling edges at $t=24$ and $t=60$.

The residual $\Fl-\Qd$ (\cref{fig:reconstruction}(e,f)) complements this picture. For the smooth
target 80\% of it lies in $20<t<30$, with the maximum at $t\approx24$. For the discontinuous target
it is localised at the switching instants at which scalar is present at $\Sfour$, where a misplaced
or smeared change of $P$ affects the flux directly (\cref{sec:mechanism}): at $t=48$ (41\% of the
squared residual, maximum $4\times10^{-4}$, i.e.\ below $10^{-3}$ of the maximum flux), $t=24$
(19\%) and $t=60$ (13\%). At $t=16$, by contrast, the scalar has not yet reached the lower outlet,
the residual is practically zero ($|\Fl-\Qd|<2\times10^{-5}$), and the corresponding edge is the
worst-reconstructed feature of the control. How well a feature of the control is recovered is thus
determined by how strongly it is observed in the flux, which is quantified in the next subsection.

\subsection{Observability of the control}\label{sec:svd}

Why does a residual of $10^{-9}$--$10^{-7}$ still leave a control error of 1--11\%, and why are
some features of the control recovered much better than others? Both questions are answered by the
singular value decomposition of the Jacobian $\mathsf{G}=\partial\boldsymbol{\Fl}/\partial
\boldsymbol{P}$ of the discrete control-to-flux map. Its entry $\mathsf{G}_{mn}$ is the change of
the flux at time $t_m$ caused by a unit change of the control at time $t_n$; row $m$ is the
gradient of $\Fl(t_m)$ and is obtained from one adjoint solution. We computed $\mathsf{G}$ on the
coarse mesh ($n=8$, $N=500$) at $P=\Pst$. In the decomposition
$\mathsf{G}=\sum_k\sigma_k\boldsymbol{u}_k\boldsymbol{v}_k^{\mathsf T}$ the right singular vectors
$\boldsymbol{v}_k$ are patterns of the control in time, and a perturbation $\epsilon\boldsymbol{v}_k$
of the control changes the flux, to first order, by $\epsilon\sigma_k\boldsymbol{u}_k$. A component
of the control along a direction with small $\sigma_k$ has therefore almost no effect on the flux:
it contributes little to the residual, little to the gradient, and cannot be recovered from the
data by any optimiser.

\begin{figure}[tbp]
  \centering
  \includegraphics[width=\textwidth]{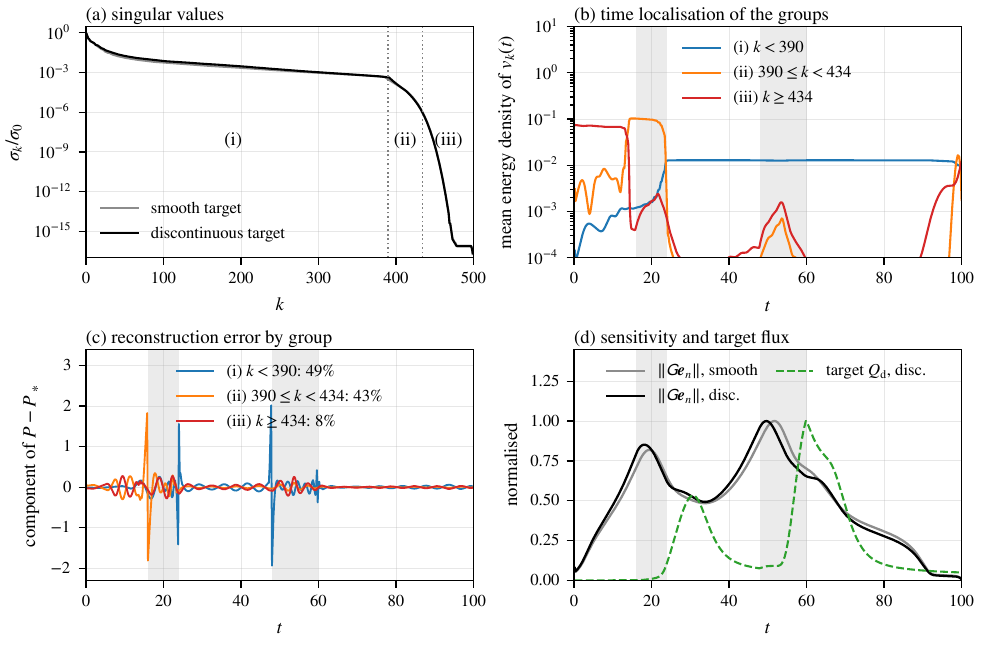}
  \caption{Singular value analysis of the control-to-flux map ($n=8$, $N=500$, at $P=\Pst$).
  (a) Normalised singular values; dotted lines separate the groups (i)--(iii). (b) Time
  localisation of the right singular vectors of each group (discontinuous target): mean of
  $v_k(t)^2$ over the group, per unit time. (c) Error $P-\Pst$ of the unregularised reconstruction
  of the discontinuous control, decomposed into the three groups (shares of the squared error in the
  legend). (d) Column norms $\|\mathsf{G}\boldsymbol{e}_n\|$, i.e.\ the sensitivity of the flux to a
  change of the control at time $t_n$, and the discontinuous target $\Qd$, both normalised by their
  maxima. Grey bands: pulses of the discontinuous $\Pst$.}
  \label{fig:svd}
\end{figure}

The singular values (\cref{fig:svd}(a)) fall into three groups; the two targets give almost
identical spectra. (i)~For $k<390$ they decrease gradually, from $\sigma_0$ to
$4\times10^{-4}\sigma_0$. The corresponding vectors extend over the whole horizon after the first
pulse (\cref{fig:svd}(b)); the first of them are smooth, the higher ones oscillate rapidly in time.
This is the familiar smoothing behaviour, in which rapid variations of the control are damped. (ii)~For $390\le k<434$
the singular values drop steeply, by two and a half orders of magnitude, to $10^{-6}\sigma_0$. These
44 vectors are localised in the first pulse: 93\% of their energy lies in $13<t<30$. (iii)~The
remaining 66 directions, $k\ge434$, have $\sigma_k<10^{-6}\sigma_0$ and are practically
unobservable. They are localised before the first pulse (89\% of their energy lies in $t<13$,
a period that contains 64 of the 500 time levels) and, to a small extent, in the last few time units, whose
effect on the flux falls beyond the horizon.

The groups reflect the two ways in which the control acts on the flux (\cref{sec:mechanism}): the
direct effect through the flow rate, which requires scalar at $\Sfour$, and the delayed effect
through the amount of diverted scalar. Before the first pulse ($P=\Pst=0$) the connecting channel
is closed by the recirculation cells, and a small change of $P$ only changes the amount of scalar
stored in them. This scalar is released when the first pulse opens the channel, so that the effect
on the flux of a change of the control at $t=2$, 5 or 10 is in each case a bump peaking at
$t\approx25$, of almost the same shape. The control in this period is therefore not irrelevant---a
change of its mean value has a clear effect (the column norm $\|\mathsf{G}\boldsymbol{e}_n\|$ at
$t=5$ is a quarter of its maximum, \cref{fig:svd}(d))---but it acts on the flux only through a few
aggregate quantities: the 64 columns of $\mathsf{G}$ that belong to $t<13$ have only about ten
singular values above $10^{-6}\sigma_0$, the first two being $0.38\sigma_0$ and $0.025\sigma_0$.
During the first pulse ($13<t\lesssim24$) the scalar has not yet reached $\Sfour$ either, the
direct effect is absent, and the control is observed only through the delayed effect: the diverted
scalar is dispersed on its way to the outlet, so that its total amount is visible in the flux but the
fine timing of the diversion is not. This is group (ii). Once the scalar passes $\Sfour$, the
direct effect makes changes of the control visible at once, and only rapid oscillations remain
weakly observable, as in group (i).

\Cref{fig:svd}(c) shows the error of the unregularised reconstruction of the discontinuous control
(mesh $n=8$, \cref{sec:regularisation}) decomposed into the three groups. Only 8\% of its energy
lies in the practically unobservable group (iii), and only 3\% in the 100 best observed directions.
The remainder is shared almost equally between group (i), 49\%, which carries the oscillations
about the edges at $t=24$, 48 and 60, and group (ii), 43\%, which carries the smearing of the first
rising edge: 81\% of the error component in group (ii) lies within $|t-16|<3$. The control error
left by a tiny residual is thus not a random scatter but consists of components that the flux
cannot see. This explains why penalties on the roughness of the control remove them at almost no
cost in $J$ (\cref{sec:regularisation}), and why a coarse parametrisation, which cannot represent
them, can recover $\Pst$ exactly (\cref{sec:realisable}).

\begin{table}[tbp]
  \centering
  \caption{Reconstruction of the switching instants of the discontinuous control without
  regularisation: target flux at the switching instant relative to its maximum, and share of the
  squared control error within $|t-t_j|<3$ at the working resolution ($n=13$) and on the coarse
  mesh ($n=8$).}
  \label{tab:edges}
  \begin{tabular}{rlccc}
    \toprule
    $t_j$ & edge & $\Qd(t_j)/\max\Qd$ & error share, $n=13$ & error share, $n=8$ \\
    \midrule
    16 & rising  & 0.001 & 58\% & 50\% \\
    24 & falling & 0.11  & 16\% & 15\% \\
    48 & rising  & 0.08  & 23\% & 31\% \\
    60 & falling & 1.00  & 1\%  & 1\% \\
    \bottomrule
  \end{tabular}
\end{table}

The same mechanism explains which switching events are reconstructed sharply (\cref{tab:edges}).
The sharper an edge, the more scalar is passing $\Sfour$ at the switching instant: the edge at
$t=60$, at the maximum of the flux, is practically exact; the edges at $t=24$ and $t=48$, at about a
tenth of the maximum, carry moderate errors; and the edge at $t=16$, before any scalar has arrived,
carries more than half of the error. Note that the column norms $\|\mathsf{G}\boldsymbol{e}_n\|$
(\cref{fig:svd}(d)) do not measure this property. The column norm at $t=16$ is larger than at
$t=60$, because a change of the control level at $t=16$ has a large delayed effect on the flux. A
shift of the edge by a fraction of a time unit, however, changes only the timing of the diversion,
which the dispersion during the transport hides; at $t=60$ the same shift changes the flow rate
while the scalar pulse is passing the outlet, and is seen directly. What matters for an edge is
the observability of its timing, not the sensitivity of the flux to the level of the control.

The bound $P\ge0$ plays a secondary role. The unregularised reconstruction oscillates about the
edges (the rising edges are smeared over about $\pm0.6$ time units on mesh $n=8$), and after a
falling edge to zero the negative part of these oscillations is clipped by the active bound, which
reduces the error there. Before a rising edge, where $\Pst=0$ as well, the bound plays no role: the
error there consists entirely of an early rise of the control ($P>\Pst$), which the bound does not
restrict. When the bound is relaxed to $\alpha=-4$, the share of the falling edge at
$t=24$ in the squared error rises from 15\% to 23\%, while the falling edge at $t=60$ remains sharp
(2\%) because it is observed directly. The reconstruction of a switching event is therefore
governed primarily by its observability, i.e.\ by the presence of scalar at the outlet, and only
secondarily by the activity of the bounds.

\subsection{Regularisation of exact data}\label{sec:regularisation}

The effect of the penalty terms \eqref{eq:reg} was first examined in a parametric study on the
coarse mesh $n=8$ ($N=500$, $\Delta t=0.2$). The targets $\Qd$ were computed on the same mesh as
the optimisation (``inverse crime'' setting \cite{ColtonKress2013,KaipioSomersalo2007}), so that
the manufactured control $\Pst$ is an exact minimiser of $J$. For each of the penalties
$\mathcal{R}_{L^2}$, $\mathcal{R}_{H^1}$ and $\mathcal{R}_{TV}$ ($\varepsilon=0.05$) the weight was
varied over $\gamma=10^{-6},\dots,10^{-2}$; all runs were limited to 100 L-BFGS-B iterations.

\begin{figure}[tbp]
  \centering
  \includegraphics[width=\textwidth]{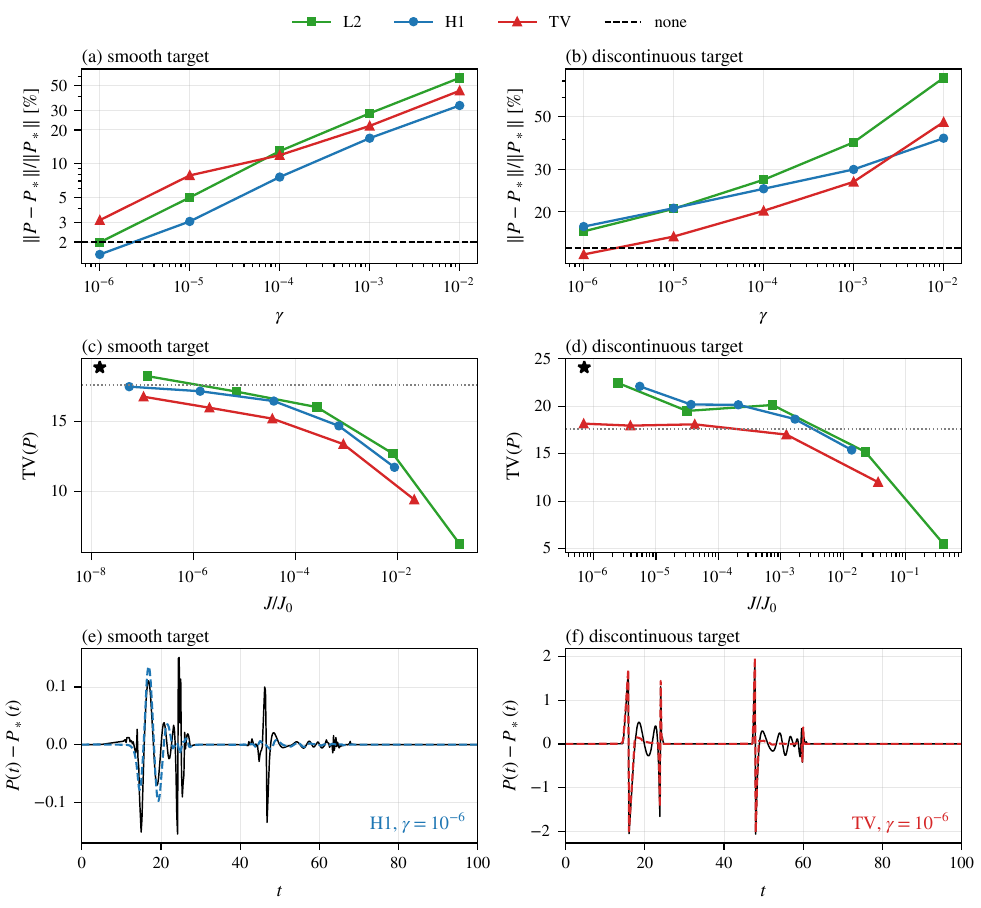}
  \caption{Regularisation with exact data (mesh $n=8$, data from the same mesh), smooth (left) and
  discontinuous (right) control. (a,b) Relative control error versus the regularisation weight
  $\gamma$; the dashed line is the unregularised result. (c,d) Trade-off between the residual
  $J/J_0$ and the total variation of the control; the star marks the unregularised solution, the
  dotted line $\mathrm{TV}(\Pst)$. (e,f) Pointwise error $P-\Pst$ of the unregularised solution
  (black) and of the solution with the matched penalty at $\gamma=10^{-6}$ (dashed).}
  \label{fig:regularisation}
\end{figure}

The relative reconstruction error is shown in \cref{fig:regularisation}(a,b). Without
regularisation the optimiser reaches $J/J_0=1.4\times10^{-8}$ for the smooth control and
$7.1\times10^{-7}$ for the discontinuous one, with control errors of 2.0\% and 14.1\%,
respectively. Weak regularisation matched to the class of the control improves the reconstruction
slightly within the iteration budget: $\mathcal{R}_{H^1}$ with $\gamma=10^{-6}$ gives 1.6\% for
the smooth control and $\mathcal{R}_{TV}$ gives 13.3\% for the discontinuous one. Beyond that, the
error grows monotonically with $\gamma$ for all three penalties: for exact data regularisation
trades accuracy for smoothness. The rate of this trade-off depends strongly on the type of
penalty. The $L^2$ term, which biases the control towards zero, is the least favourable: at
$\gamma=10^{-2}$ it reduces the amplitude of both pulses and the error exceeds 55\%.

The trade-off curves in \cref{fig:regularisation}(c,d) use the total variation $\mathrm{TV}(P)$
as a common measure of how irregular the control is, for all penalties. It is also the natural
measure from the point of view of the actuator: $\mathrm{TV}(P)=\int_0^T|\dot P|\ud t$ is the total
change of pressure that the actuator has to execute over the horizon. For both controls
$\mathrm{TV}(\Pst)=17.6$. The unregularised solution of the discontinuous case has
$\mathrm{TV}(P)=24.1$; the excess of about 40\% is due to oscillations of the plateaux, of the kind
observed in \cite{Gorecki2017}. The TV penalty removes them already at $\gamma=10^{-6}$
($\mathrm{TV}(P)=18.2$) without increasing the residual ($J/J_0=7.0\times10^{-7}$). Along each
curve the residual increases by several orders of magnitude while $\mathrm{TV}(P)$ decreases only
moderately, i.e.\ the map $P\mapsto\Fl$ is much more sensitive to the amplitude and timing of
the pulses than to their fine structure.

The pointwise errors in \cref{fig:regularisation}(e,f) show where the reconstruction fails. For
the smooth control the error is a weak oscillation around the pulses, mainly around the first one;
the $H^1$ penalty removes the narrow spikes at $t\approx24$ and $t\approx46$, but hardly changes the
slower oscillation at $t\approx15$--20. For the discontinuous control the error is concentrated at
the discontinuities, but not uniformly: the intervals $|t-16|<3$ and $|t-48|<3$ around the two
rising edges contain 80\% of the squared error, the first falling edge ($t=24$) 15\%, and the second
falling edge ($t=60$) about 1\%, the same ranking as at the working resolution
(\cref{tab:edges}). In the measures \eqref{eq:edgeshift}, the unregularised reconstruction has
$|\delta_j|\le0.03$ for all four edges, i.e.\ much less than one time step ($\Delta t=0.2$), and a
plateau error of 5.3\%; with the TV penalty ($\gamma=10^{-6}$) $|\delta_j|\le0.01$ and the plateau
error drops to 2.6\%. The optimal control therefore switches at the right instants and holds the
right levels; what is lost is only the sharpness of the rising edges, which are smeared over about
$\pm0.6$ time units.

\subsection{Noisy data and the choice of the weight}\label{sec:noise}

\begin{figure}[tbp]
  \centering
  \includegraphics[width=\textwidth]{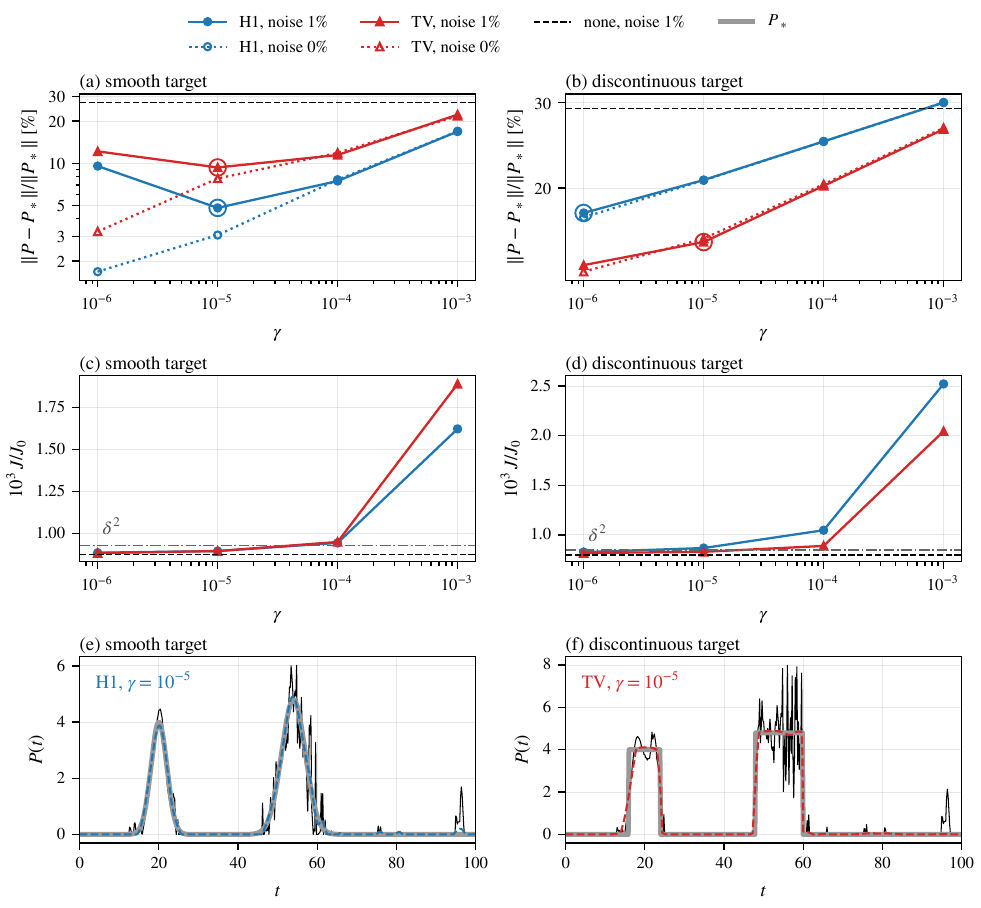}
  \caption{Non-synthetic data (targets computed on mesh $n=18$, optimisation on $n=8$), smooth
  (left) and discontinuous (right) control. (a,b) Relative control error versus $\gamma$ for the
  $H^1$ and TV penalties, with 1\% noise (solid) and without noise (dotted); dashed line:
  unregularised result with noise; open circles: weights selected by the discrepancy principle.
  (c,d) Residual $J/J_0$ with noise; dash-dotted line: noise level $\delta^2$; dashed line:
  unregularised residual. (e,f) Controls reconstructed from noisy data without regularisation
  (black) and with the matched penalty at $\gamma=10^{-5}$ (dashed), compared with $\Pst$ (grey).}
  \label{fig:noise}
\end{figure}

In practice the dosing target does not come from the discrete model used in the optimisation. To
avoid the inverse crime, the targets were computed on the fine mesh $n=18$, while the optimisation
was carried out on $n=8$; in addition, independent Gaussian noise with standard deviation
$0.01\max_t|\Qd|$ was added at each time level. We measure the noise level by
\begin{equation*}
  \delta^2=\frac{1}{J_0}\,\frac12\int_0^T\bigl(\Qd^{\delta}-\Qd\bigr)^2\ud t ,
\end{equation*}
i.e.\ by the normalised objective \eqref{eq:J} that the noise alone would produce;
$\delta^2=9.3\times10^{-4}$ for the smooth and $8.5\times10^{-4}$ for the discontinuous target. The
results are summarised in \cref{fig:noise}.

The model mismatch alone (data from $n=18$ without noise, dotted lines in
\cref{fig:noise}(a,b)) has hardly any effect: the unregularised errors are 1.9\% and 13.9\%,
essentially the same as for data from the optimisation mesh. This is consistent with the
mesh-convergence study of \cref{sec:verification}. The response to noise is much more dramatic.
Without regularisation the optimiser drives the residual below the noise level
($J/J_0=8.7\times10^{-4}$ and $8.0\times10^{-4}$), i.e.\ it fits the noise, and the reconstructed
controls are dominated by large-amplitude high-frequency oscillations (\cref{fig:noise}(e,f)): the
control errors are 27\% and 29\%, and the total variation is 75 and 120 instead of 17.6. These
values were obtained after 100 iterations; since the noise components are fitted last, a longer
optimisation would make them worse, which is the familiar semi-convergence of iterative methods for
ill-posed problems \cite{Engl1996,Hanke1995,Hansen2010}.

With regularisation the error curves have a distinct minimum (\cref{fig:noise}(a,b)). For the
smooth control the $H^1$ penalty with $\gamma=10^{-5}$ gives 4.8\%; the TV penalty is less
suitable (9.3\%). For the discontinuous control the TV penalty gives 13.9\% at $\gamma=10^{-6}$ and
15.5\% at $\gamma=10^{-5}$, i.e.\ practically the accuracy attainable from noise-free data, while
$H^1$ yields 17.8\% at best. In terms of the edge shifts and plateau errors, the TV-regularised
controls from noisy data have $|\delta_j|\le0.05$ and plateau errors of 5--6\%, whereas the
unregularised one has a plateau error of 27\%: noise destroys the plateaux, not the timing of the
switching. The choice of the penalty, matched to the expected class of controls, is thus at least
as important as the choice of its weight.

The weight can be selected without the knowledge of $\Pst$ by the discrepancy principle
\cite{Engl1996}: choose the largest $\gamma$ for which the residual does not exceed the noise
level, $J/J_0\le\delta^2$ (\cref{fig:noise}(c,d)). Since $\gamma$ was varied only in steps of a factor of ten, the rule can only pick one of these
values; it picks
the error-minimising weight in three of the four cases (open circles in \cref{fig:noise}(a,b));
for TV in the discontinuous case it selects $\gamma=10^{-5}$ instead of $10^{-6}$, at the cost of
1.6 percentage points of the control error. On this basis the computations at the working
resolution at the end of this subsection and in \cref{sec:attainability} use $\gamma=10^{-5}$,
with the $H^1$ penalty for the smooth target and the TV penalty for the discontinuous and
unattainable ones.

To check that these conclusions do not depend on the particular realisation of the noise, the
computations without regularisation and with $\gamma=10^{-6}$ and $10^{-5}$ were repeated for four
further realisations. Over the five realisations the control errors (mean $\pm$ standard
deviation) are $32\pm3\%$ and $38\pm5\%$ without regularisation, $5.7\pm1.7\%$ for the smooth
control with the $H^1$ penalty ($\gamma=10^{-5}$), and $16.7\pm1.0\%$ ($\gamma=10^{-5}$) and
$18.5\pm2.8\%$ ($\gamma=10^{-6}$) for the discontinuous control with the TV penalty. The first
realisation was thus a favourable one, in particular for TV with $\gamma=10^{-6}$; in four of the
five realisations, and on average, the weight $\gamma=10^{-5}$ selected by the discrepancy principle
gives the smaller error, which is moreover less sensitive to the noise. The ranking of the
penalties ($H^1$ for the smooth, TV for the discontinuous control) is the same for all
realisations.

The discrepancy principle also adapts the weight to the noise level. Repeating the scan for noise
of 0.5\% and 2\% of the maximum flux ($\delta^2=2.3\times10^{-4}$ and $3.7\times10^{-3}$ for the
smooth, $2.1\times10^{-4}$ and $3.4\times10^{-3}$ for the discontinuous target), the rule selects
$\gamma=10^{-5}$ and $10^{-4}$, respectively, for the smooth target, and $\gamma=10^{-5}$ for TV in
the discontinuous case. In four of the eight combinations of noise level, target and penalty this
is the error-minimising weight of the grid and in three it is the neighbouring one, at the cost of
at most 2.2 percentage points; in the remaining case ($H^1$, discontinuous target, 0.5\%) no weight
satisfies $J/J_0\le\delta^2$, which correctly signals that this penalty cannot reproduce the data to
the noise level. With the selected weights the error of the smooth control grows with the noise
level (3.3\%, 5.7\% on average and 7.6\% for 0.5\%, 1\% and 2\%), whereas that of the
discontinuous control stays at 15--17\%, being dominated by the smearing of the edges rather than
by the noise.

These conclusions are confirmed at the working resolution ($n=13$, $N=1000$, data from $n=18$,
up to 150 L-BFGS-B iterations). The model mismatch alone is again harmless: without
regularisation the control errors are 1.4\% and 11.2\% (plateau error 3.6\%). With noise and
without regularisation the errors grow to 53\% and 48\%, with total variations of 182 and 284,
i.e.\ 1.7--2 times the errors and 2.4 times the total variations obtained after 100 iterations on
mesh $n=8$, as expected from semi-convergence. With $\gamma=10^{-5}$ the $H^1$ penalty gives 3.0\%
for the smooth control from noise-free and 4.3\% from noisy data (TV: 8.1\% and 9.1\%), and the TV
penalty gives 13.8\% and 15.4\% for the discontinuous control, with plateau errors of 2.1\% and
4.0\% and edge shifts $|\delta_j|\le0.06$ ($H^1$: 20.7\% and 20.6\%). Regularisation thus makes the
result practically insensitive to noise of this level.

\subsection{Unattainable targets and the limits of dosing}\label{sec:attainability}

The third target (\cref{sec:testcases}) prescribes two trapezoidal dosing pulses superimposed on
the uncontrolled response. It is not generated by any admissible control, so that the attainable
residual reflects the physical limits of pressure-driven dosing rather than the accuracy of the
reconstruction. All results in this section were obtained at the working resolution, without
regularisation and with the TV penalty ($\gamma=10^{-5}$); on mesh $n=8$ the residuals are the same
to two significant digits.

\begin{figure}[tbp]
  \centering
  \includegraphics[width=\textwidth]{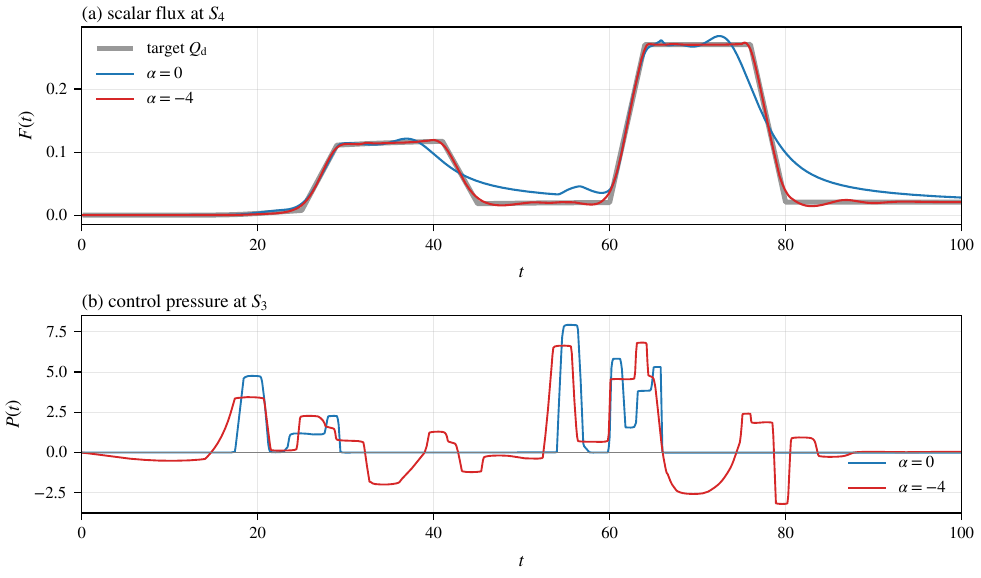}
  \caption{Unattainable target (working resolution, TV penalty, $\gamma=10^{-5}$). (a) Target and
  optimal fluxes for the lower bound $\alpha=0$ and $\alpha=-4$; (b) the corresponding controls.}
  \label{fig:rect2}
\end{figure}

With the admissible range $0\le P\le8$ the optimal control reproduces the rising parts and the
plateaux of both pulses, but not their decay (\cref{fig:rect2}): after each pulse the flux
decreases much more slowly than required. Most of the residual, $J/J_0=3.5\times10^{-2}$, comes
from these intervals, over half of it (53\%) from the decay of the second pulse ($76<t<85$). The
reason is the wash-out of the scalar: once the scalar has been diverted to the lower channel, it is
carried to $\Sfour$ by the throughflow, and with $P\ge0$ the control can only stop diverting more of
it, not remove what is already on its way. The lower bound is active for about 80\% of the horizon,
including the decays, and without regularisation the upper bound $P=8$ is also reached at the onset
of the second pulse. Regularisation is here practically free: the TV penalty almost halves the
total variation of the control (from 88 to 49) and keeps it just below the upper bound
($P\le7.94$), while the residual changes only in the third digit ($J/J_0=3.52\times10^{-2}$ and
$3.53\times10^{-2}$).

Allowing negative pressures at $\Sthree$ ($\alpha=-4$) changes the picture qualitatively. A
negative $P$ draws the flow towards the upper outlet and removes the scalar from the lower channel
before it reaches $\Sfour$; the decays are then followed closely (\cref{fig:rect2}(a)) and the
residual drops to $J/J_0=2.4\times10^{-4}$ without regularisation and $6.0\times10^{-4}$ with the
TV penalty, i.e.\ by factors of about 150 and 60. Without regularisation the control is very rough (total
variation 271) and touches both bounds; the TV penalty reduces the total variation fourfold (to 66)
and keeps the control strictly inside the admissible range ($P\ge-3.2$), at the price of a 2.5
times larger, but still very small, residual.

\begin{figure}[tbp]
  \centering
  \includegraphics[width=\textwidth]{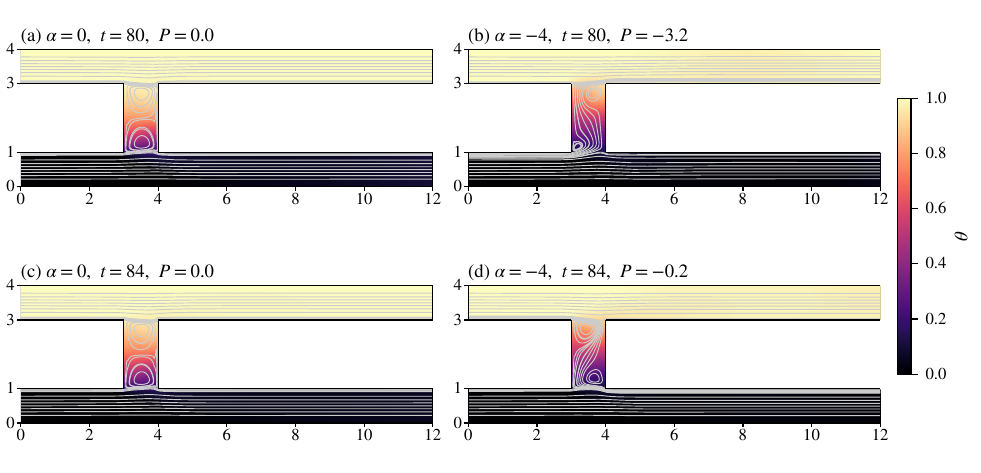}
  \caption{Unattainable target, decay of the second pulse: scalar concentration and streamlines
  for the optimal TV-regularised controls with $\alpha=0$ (left) and $\alpha=-4$ (right) at
  $t=80$, where the control with $\alpha=-4$ attains its minimum, and at $t=84$ (working
  resolution).}
  \label{fig:suction}
\end{figure}

The negative phases of the regularised control (\cref{fig:rect2}(b)) do not coincide with the
decays of the target but precede them. The two longest ones, with minima of $-2.0$ at $t\approx34$
and $-2.6$ at $t\approx70$, lie on the plateaux of the target pulses: they begin 9--10 time units and reach their minima
6--7 units before the decays begin at $t=41$ and $t=76$, i.e.\ about one transport time from the
connecting channel to $\Sfour$ ahead: the scalar that would otherwise arrive at $\Sfour$ during the decay is diverted to
the upper outlet while it is still near the connecting channel. Only the short, deepest phase at
the end of the second decay ($P=-3.2$ at $t\approx80$) coincides with the decay itself.
\Cref{fig:suction} shows how suction acts there. With $\alpha=0$ the connecting channel, filled
with scalar during the pulse, is closed again by the recirculation cells once $P=0$
(\cref{sec:mechanism}); the scalar stored in the lower cell leaks into the lower channel along its
upper wall and sustains the flux after the target has dropped (\cref{fig:suction}(a,c)). Suction
at $\Sthree$ reverses the flow in the connecting channel, so that its lower part is flushed with
scalar-free fluid from the lower channel and the stored scalar is carried to the upper outlet
(\cref{fig:suction}(b,d)).

Suction also reduces the flow rate through $\Sfour$, at $t=80$ only slightly (from 1.00 to 0.94),
over the whole horizon to no less than 0.72. This reduction contributes to the decay of the flux,
but it cannot be its main cause: during the decay of the second pulse the target flux drops by a
factor of about 13 (from 0.27 to 0.02) within four time units, whereas the flow rate changes by at
most 28\%. The decay is achieved mainly by the removal of the scalar from the lower channel and the
connecting channel. Even with suction the decay of the second pulse remains the largest single
source of the residual: it contributes 67\% of it without regularisation and 41\% with the TV
penalty. In all cases the flow rates through both outlets stay positive (at least 0.38 at $\Sthree$
and 0.72 at $\Sfour$), so that no backflow occurs and the outflow conditions remain meaningful.

Physically, nothing in the problem prevents this mechanism from being pushed further. To stop the
flux through $\Sfour$ quickly, more fluid has to be drawn quickly through $\Sthree$; the flow in the
connecting channel is then reversed and the excess scalar leaves through the upper outlet, and a
still stronger suction would eventually reverse the flow through $\Sfour$ itself. In the present
formulation this is limited only by the bounds on $P$ and, indirectly, by the TV penalty, which
penalises the total change of pressure. In a real device the limits are, in addition, the rate at
which the actuator can change the pressure and the power it can deliver; the robustness study of
\cref{sec:robustness} shows that the gain from suction is indeed available only with a fast
actuator.

\subsection{Realisable controls}\label{sec:realisable}

\begin{figure}[tbp]
  \centering
  \includegraphics[width=\textwidth]{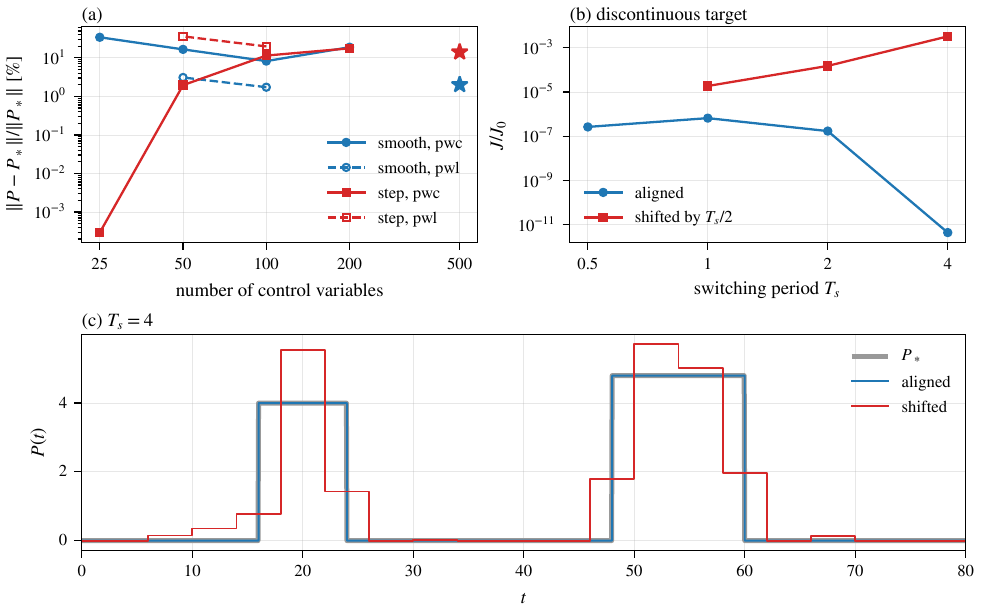}
  \caption{Optimisation in spaces of realisable controls (mesh $n=8$, no regularisation).
  (a) Reconstruction error versus the number of control variables for piecewise-constant (pwc,
  solid) and piecewise-linear (pwl, dashed) controls; stars: full parametrisation.
  (b) Discontinuous target: residual for switching grids aligned with the jumps of $\Pst$ and
  shifted by $T_s/2$. (c) Optimal controls for $T_s=4$ on the aligned and shifted grids.}
  \label{fig:param}
\end{figure}

A control that changes at every time step cannot be realised by a valve or a pressure controller.
Instead of simplifying the optimal control a posteriori, we optimise directly in spaces of
realisable controls: piecewise-constant controls (zero-order hold) with switching period $T_s$,
which model a digital controller, and continuous piecewise-linear controls with nodes every $T_s$
(\cref{sec:optimisation}). The study was carried out on mesh $n=8$ without regularisation, with at
most 100 L-BFGS-B iterations as in \cref{sec:regularisation}; results are shown in
\cref{fig:param}.

For the smooth target the error of the reconstructed control is a trade-off between approximation
and stability (\cref{fig:param}(a)). Piecewise-linear controls perform best: with 100 variables
($T_s=1$) the error is 1.7\%, slightly below that of the full parametrisation (2.0\% with 500
variables). Piecewise-constant controls are limited by approximation for long periods: for $T_s=4$
the error (34\%) is close to that of the best $L^2$ approximation of $\Pst$ in this space (32\%). For
short periods a different effect appears. The smooth $\Pst$ is not contained in the
piecewise-constant spaces, so that the data are not attainable within them, and the approximation
error plays the role of noise in the data: for $T_s=0.5$ (200 variables) the best approximation of
$\Pst$ has an error of 3.9\% and gives $J/J_0=7.7\times10^{-7}$, but the optimiser finds a control
with a smaller residual ($2.5\times10^{-7}$) and a much larger error (19\%), which fits the
approximation error by components of the control that are weakly observable
(\cref{sec:svd}). The finer the space, the more such components it contains. The best compromise is
$T_s=1$ with 8.2\%, which is practically the approximation limit of this space (7.8\%); at the working resolution
the same parametrisation gives the same error (8.2\%). Since the full parametrisation contains
$\Pst$, it does not suffer from this effect.

For the discontinuous target the switching instants of $\Pst$ are multiples of all the periods
considered, so that every piecewise-constant space contains $\Pst$ exactly. Nevertheless the
reconstruction error increases with the number of variables, from $3\times10^{-4}\%$ for $T_s=4$ (25
variables, $J/J_0=4.5\times10^{-12}$, i.e.\ $\Pst$ is recovered exactly for all practical purposes)
to 2.0\% for $T_s=2$, 11\% for $T_s=1$ and 17.7\% for $T_s=0.5$, compared with 14.1\% for the full
parametrisation. Here the data are attainable in every space, and the errors reflect the
incomplete convergence of the optimisation in the weakly observable directions: the coarser the
space, the fewer such directions it contains, and the faster the optimiser reaches $\Pst$. At the
working resolution the error for $T_s=1$ is 7.6\% (plateau error 3.2\%), compared with 11.1\% for
the full parametrisation (\cref{sec:reconstruction}). Reducing the resolution of the controller thus
removes precisely those directions in which the problem is ill-conditioned, and acts as a
regularisation without any bias. This advantage, however, depends critically on the
synchronisation of the controller with the target: when the switching grid is shifted by $T_s/2$,
so that the jumps of $\Pst$ fall in the middle of the switching intervals, the residual grows from
$7\times10^{-7}$ to $1.9\times10^{-5}$ for $T_s=1$, i.e.\ by more than an order of magnitude, from
$1.7\times10^{-7}$ to $1.5\times10^{-4}$ for $T_s=2$, and from $4.5\times10^{-12}$ to
$3.3\times10^{-3}$ for $T_s=4$ (\cref{fig:param}(b,c)). A coarse digital controller is therefore beneficial only when its clock is
synchronised with the changes of the desired dosing profile; otherwise fast switching is
preferable.

For the unattainable target the piecewise-constant parametrisation costs nothing for $T_s\le2$
($J/J_0=3.49$--$3.56\times10^{-2}$ against $3.49\times10^{-2}$ for the full control), while
$T_s=4$ raises the residual to $5.0\times10^{-2}$. At the working resolution the piecewise-constant
control with $T_s=1$ gives $J/J_0=3.53\times10^{-2}$, the same as the full control.

\subsection{Robustness to actuator imperfections}\label{sec:robustness}

\begin{figure}[tbp]
  \centering
  \includegraphics[width=\textwidth]{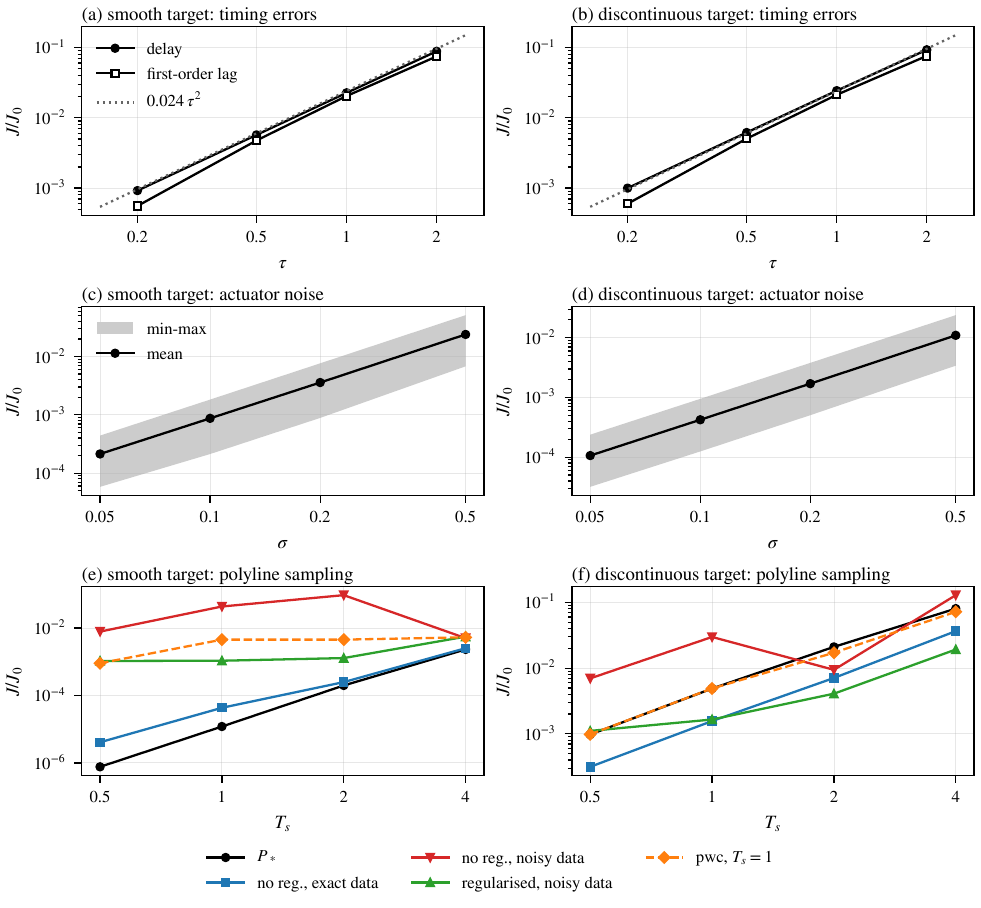}
  \caption{Robustness of the controls to imperfect realisation (working resolution); smooth target
    left, discontinuous right. (a,b) Timing errors: transport delay and first-order lag applied to
    $\Pst$; the grey band (barely visible) shows the range over all controls fitting exact data
    with $J/J_0<10^{-4}$. (c,d) Actuator noise applied to $\Pst$: mean and range over ten
    realisations. (e,f) Realisation as a polyline through samples taken every $T_s$, for $\Pst$
    and for selected optimal controls: unregularised from exact data, unregularised and regularised
    from noisy data (mesh $n=18$, 1\% noise; $H^1$ for the smooth and TV for the discontinuous
    target, $\gamma=10^{-5}$), and piecewise constant with $T_s=1$.}
  \label{fig:robustness}
\end{figure}

An optimal control is useful only if it can be realised by a real pressure controller, which
introduces delays, finite response times, limited resolution and noise, and which may be able to
produce only simplified waveforms. We therefore apply to every control obtained in the previous
subsections at the working resolution, and to the manufactured controls $\Pst$ themselves, seven
perturbations, each with four values of its parameter, and evaluate the objective of the perturbed
control (clipped to the admissible range). Times are measured in convective units $H/U$. The
perturbations fall into three classes:
\begin{itemize}
  \item timing errors: a transport delay $\tau$ and a first-order actuator lag with time constant
    $\tau$ ($\tau=0.2$, 0.5, 1, 2);
  \item amplitude errors: coloured noise (an AR(1) process with correlation time 0.5 and standard
    deviation $\sigma=0.05$--0.5, i.e.\ 1--10\% of the maximum pressure; ten realisations) and
    quantisation with step 0.1--1;
  \item waveform simplification: a polyline through the samples $P(kT_s)$, a zero-order hold of
    the interval averages, and smoothing by a triangular kernel of width $T_s$ ($T_s=0.5$, 1, 2,
    4).
\end{itemize}
The main results are shown in \cref{fig:robustness}.

\emph{Timing errors dominate and are practically the same for all controls that fit the data
well.} A delay $\tau$ of $\Pst$ gives $J/J_0\approx0.023\,\tau^2$ for the smooth and
$0.025\,\tau^2$ for the discontinuous target (\cref{fig:robustness}(a,b)). This follows from a
simple argument. When the control acts, the flow and the scalar field near the connecting channel
are practically steady ($\Pst$ vanishes before $t\approx13$), so that the system is nearly
time-invariant and a delayed control produces, to a good approximation, a delayed flux. Then
$J(\tau)\approx\frac12\int_0^T\bigl(\Qd(t-\tau)-\Qd(t)\bigr)^2\ud t\approx\frac12\tau^2\int_0^T
\dot Q_{\mathrm{d}}^2\ud t$, and the coefficient $\frac12\int_0^T\dot Q_{\mathrm{d}}^2\ud t/J_0$
computed from the targets is 0.023 and 0.025, in agreement with the perturbed solutions to within
3\%. The coefficient is a property of the target, and its similarity for the two targets is a
coincidence. The first-order lag is less harmful for small $\tau$ and practically equivalent to a
delay for $\tau\ge1$. The values obtained for all controls that fit exact data well
($J/J_0<10^{-4}$ before perturbation; 9 and 7 controls) differ from those for $\Pst$ by less than
2\% (6\% for the lag $\tau=0.2$); the same was found on mesh $n=8$ for 22 and 23 controls. For
controls with larger residuals, or for unattainable targets, the perturbation adds to the
unperturbed residual (see below). The tiny residuals obtained in the reconstruction tests
($10^{-9}$--$10^{-7}$) are therefore of no practical significance: already a delay of $0.2$ gives
$J/J_0\approx10^{-3}$, the level of the residual attained for data with 1\% noise. Conversely, a
dosing accuracy of this order requires the timing of the actuator to be known to about $0.2$
convective time units.

\emph{Amplitude errors are moderate.} Actuator noise gives $J/J_0\approx0.09\,\sigma^2$ for the
smooth and $0.04\,\sigma^2$ for the discontinuous target; individual realisations give between a
quarter and twice the mean value (\cref{fig:robustness}(c,d)), and again practically the same for all
well-fitting controls. Noise of 2\% of the maximum pressure ($\sigma=0.1$) thus costs
$J/J_0\approx4$--$9\times10^{-4}$. Quantisation with a step of up to 1 gives at most
$2\times10^{-4}$ for the smooth target; for the discontinuous target it is harmless as long as the
plateau levels are representable and costs up to $2\times10^{-3}$ otherwise.

\emph{Waveform simplification separates the strategies.} Averaging and smoothing (zero-order hold,
triangular kernel) over intervals up to $T_s=2$ cost at most $2\times10^{-4}$ for both targets.
Sampling with linear interpolation is equally harmless for the smooth $\Pst$, but not for the
discontinuous one, whose jumps it replaces by ramps of length $T_s$ (\cref{fig:robustness}(e,f));
a discontinuous control should not be realised in this way. The differences between the strategies
appear here. The unregularised control obtained from noisy data, whose irregular fine structure
was fitted to the noise, loses its accuracy under sampling: for the smooth target and $T_s=1$ its
objective rises from $1.0\times10^{-3}$ to $4.3\times10^{-2}$, against $1.1\times10^{-3}$ for the
$H^1$-regularised control from the same data, which behaves like $\Pst$ on top of the noise level;
for the discontinuous target the corresponding values are $3.0\times10^{-2}$ and
$1.7\times10^{-3}$ (TV). Similarly, a control optimised as piecewise constant must be realised as
piecewise constant: implemented as a polyline with $T_s=0.5$ the $T_s=1$ control of
\cref{sec:realisable} gives $9.0\times10^{-4}$ instead of $1.1\times10^{-7}$ for the smooth target,
while a zero-order hold leaves it as robust as $\Pst$. Regularisation and an appropriate
parametrisation are thus not only remedies for ill-posedness but also make the control robust with
respect to its realisation.

\emph{Unattainable targets.} For the unattainable target with $\alpha=0$ the perturbations add to
the physical residual of $3.5\times10^{-2}$; a delay $\tau=1$ raises it to $5.6\times10^{-2}$. The
gain obtained by admitting negative pressures ($\alpha=-4$, residuals $2.4\times10^{-4}$ and
$6.0\times10^{-4}$) is, in contrast, fragile: a delay of $0.2$ already raises the objective to
$1.5$--$1.8\times10^{-3}$, and sampling with $T_s=1$ to $4.0\times10^{-2}$ for the unregularised
control, against $1.4\times10^{-3}$ for the TV-regularised one. Active suction is worth
implementing only with a fast and well-characterised actuator.

%% file: sec_conclusions.tex
\section{Conclusions}\label{sec:conclusions}

We have studied the optimal control of time-dependent scalar dosing in an H-shaped duct, in which
the flux of a passive scalar through one outlet is steered by the pressure imposed at the other.
The guiding question was which features of the optimal controls are physical, i.e.\ dictated by
the transport in the duct, and which merely reflect the indeterminacy of the control problem or the
numerical method. The main conclusions are as follows.

\emph{Ill-posedness and its physical origin.} The control-to-flux map is strongly smoothing, and
its singular value analysis shows which features of a control the dosing flux can see. The
pressure acts on the flux directly, through the flow rate, only when scalar is present at the
outlet, and otherwise only with a delay, through the amount of scalar diverted, whose timing is
blurred by dispersion. Control values before the first pulse act on the later flux only through
about ten aggregate combinations, and the fine timing of the control during the first pulse, before
the scalar has reached the outlet, is only weakly observable. Unregularised optimal controls
therefore contain components that do not affect the dosing: oscillations of the plateaux, smearing
of the edges and, with noisy data, large-amplitude high-frequency oscillations (total variation
increased four- to sixteenfold, control errors of 27--53\%). These features are not physical and
must not be interpreted as such.

\emph{What is reconstructed reliably.} The timing of the switching events is recovered to
about half a time step in all cases ($|\delta_j|\le0.06$ at the working resolution), including
noisy data, and the plateau levels to within a few per cent
once a penalty matched to the class of the control is used. The sharpness of an edge is governed by
its observability: edges that occur while the scalar passes the outlet are sharp, whereas the first
rising edge, before any scalar has reached the outlet, is smeared and carries most of the error. An
active bound on the control additionally keeps falling edges to zero sharp.

\emph{Limits of dosing.} When only non-negative pressures are admissible, the decay of a dosing
pulse cannot be faster than the wash-out of the scalar already diverted to the measured outlet;
this limits the attainable residual to a few per cent of the uncontrolled one. Admitting moderate
negative pressures removes this limitation and reduces the residual by a factor of 60--150,
without backflow at either outlet.

\emph{Robustness} (\cref{sec:robustness}). The realisation of the control matters far more than the
residual of the optimisation. Timing errors of the actuator dominate: a delay $\tau$ costs
$J/J_0\approx\tfrac12\tau^2\int_0^T\dot Q_{\mathrm{d}}^2\ud t/J_0$ ($0.023$--$0.025\,\tau^2$ for the
present targets), practically independently of the control as long as it fits the data well, so that residuals below $10^{-3}$ are meaningful only if the actuator
timing is known to about $0.2$ convective time units. Actuator noise and quantisation of a few
per cent of the maximum pressure are less harmful. Simplified waveforms are where the strategies
differ: controls fitted to noise without regularisation, and piecewise-constant controls realised
in any other way than as designed, lose one or more orders of magnitude of accuracy, whereas regularised
controls are as robust as the manufactured ones. The large gain from admitting negative pressures
for unattainable targets is lost already for delays of $0.2$.

\emph{Regularisation and realisable controls.} The penalty should be matched to the expected class
of controls: $H^1$ for smooth and total variation for switching controls; the $L^2$ penalty is the
least suitable. With noisy data the discrepancy principle selects a near-optimal weight
($\gamma=10^{-5}$ for 1\% noise), reducing the control error from 27--53\% to 4--15\%. Optimising
directly in a space of realisable controls is a regularisation without bias: a switching control
with 25 variables recovers the manufactured control exactly, provided that the switching grid is
synchronised with the desired profile; with a misaligned grid the residual grows by one to nine orders
of magnitude.

\emph{Gradient consistency.} The exact discrete adjoint of the semi-implicit backward Euler and
BDF2 schemes yields gradients correct to round-off, whereas the discretised continuous adjoint is
accurate to a relative error of $10^{-4}$--$10^{-3}$; the difference decreases in proportion to the
time step and thus arises from the time discretisation. Omitting the adjoint transpose-convection term $(\grad\vu)^{\mathsf T}\vw$, a
simplification encountered in practice, changes the gradient by about 8\% and directional
derivatives by up to 12\%, about two orders of magnitude more than the choice between the
continuous and discrete approaches. The discrete adjoint also inherits the stability of the primal scheme.
In the optimisation itself this difference is immaterial: driven by the
continuous or the discrete gradient, L-BFGS-B and MMA follow practically the same convergence
histories and reach the same controls, down to residuals of $10^{-9}$--$10^{-7}$; the choice of the
optimiser matters more than the choice of the gradient.

\emph{Discretisation.} With a parabolic inflow profile the dosing flux is insensitive to the mesh
at the level of $10^{-3}$, and the time of its maximum falls on the same time level on all meshes; the uniform
inflow profile used previously limits the convergence of the flux to first order because the
discrete inflow rate depends on the mesh. The features of the optimal controls discussed in this
paper are therefore not artefacts of the discretisation.

The framework extends directly to other actuators and objectives, e.g.\ to controls at both
outlets, to targets defined in terms of concentration rather than flux, and to three-dimensional
devices, where the efficiency of the adjoint method becomes indispensable.

%% file: app_adjoint.tex
\section{Derivation of the adjoint problem}\label{app:adjoint}

We derive \eqref{eq:adj-scalar}--\eqref{eq:gradient} from the stationarity conditions
\eqref{eq:kkt} of the Lagrangian \eqref{eq:lagrangian}. The result corrects the derivation in
\cite{Gorecki2017}: the sensitivity is evaluated on $\Sthree$ instead of $\Sfour$, and the sign of
the control term is consistent with \eqref{eq:ns-bc}. We write
$\langle\cdot\rangle=\int_0^T\!\int_\Om\cdot\ud\Om\ud t$ and
$\langle\cdot\rangle_S=\int_0^T\!\int_S\cdot\ud S\ud t$.

\medskip
The admissible states satisfy the conditions in \eqref{eq:ns-bc} and \eqref{eq:scalar-bc} that do
not involve the control, and the initial conditions. The admissible directions
$\tilde y=(\tilde\vu,\tilde p,\tilde\theta)$ therefore satisfy
\begin{equation}\label{eq:app-dirs}
  \begin{gathered}
  \tilde\vu=\bm{0}\ \text{on } \Gamma\cup\Sone\cup\Stwo,\qquad
  \tilde\theta=0\ \text{on } \Sone\cup\Stwo,\\
  \dn{\tilde\theta}=0\ \text{on } \Gamma\cup\Sthree\cup\Sfour,\\
  \tilde\vu(\cdot,0)=\bm{0},\qquad \tilde\theta(\cdot,0)=0,
  \end{gathered}
\end{equation}
while the outflow traction $\tilde p\vn-\nu\partial_n\tilde\vu$ on $\Sthree\cup\Sfour$ is
unrestricted, because the corresponding conditions are enforced through $\bm{\mu}$.

\paragraph{Derivative of the objective}
\begin{equation}\label{eq:app-dJ}
  J_y[\tilde y] = \int_0^T r(t)\int_{\Sfour}\bigl(\theta\,\vn\cdot\tilde\vu + (\vu\cdot\vn)\,\tilde\theta\bigr)\ud S\ud t .
\end{equation}

\paragraph{Derivative of the flow constraints}
The derivative of the flow terms of \eqref{eq:lagrangian} in the direction $(\tilde\vu,\tilde p)$ reads
\begin{equation}
  \begin{split}
  \mathcal{L}^{\mathrm{flow}}_y[\tilde y] &= \bigl\langle(\partial_t\tilde\vu + (\grad\tilde\vu)\vu + (\grad\vu)\tilde\vu
  + \grad\tilde p - \nu\Lap\tilde\vu)\cdot\vw\bigr\rangle - \langle(\dive\tilde\vu)\,q\rangle\\
  &\quad - \Bigl\langle\Bigl(\tilde p\,\vn - \nu\dn{\tilde\vu}\Bigr)\cdot\bm{\mu}\Bigr\rangle_{\Sthree\cup\Sfour}.
  \end{split}
\end{equation}
Integrating by parts term by term and using $\dive\vu=0$, $\vu=\bm{0}$ on $\Gamma$ and
\eqref{eq:app-dirs},
\begin{align}
  \langle\partial_t\tilde\vu\cdot\vw\rangle &= \int_\Om\vw(T)\cdot\tilde\vu(T)\ud\Om - \langle\tilde\vu\cdot\partial_t\vw\rangle,\\
  \langle((\grad\tilde\vu)\vu)\cdot\vw\rangle &= \langle(\vu\cdot\vn)\,\vw\cdot\tilde\vu\rangle_{\Sthree\cup\Sfour}
      - \langle\tilde\vu\cdot(\grad\vw)\vu\rangle,\\
  \langle((\grad\vu)\tilde\vu)\cdot\vw\rangle &= \langle\tilde\vu\cdot(\grad\vu)^{\mathsf T}\vw\rangle,\\
  \langle\grad\tilde p\cdot\vw\rangle &= \langle\tilde p\,\vw\cdot\vn\rangle_{\partial\Om} - \langle\tilde p\,\dive\vw\rangle,\\
  -\nu\langle\Lap\tilde\vu\cdot\vw\rangle &= -\nu\Bigl\langle\dn{\tilde\vu}\cdot\vw\Bigr\rangle_{\partial\Om}\\
      &\quad + \nu\Bigl\langle\tilde\vu\cdot\dn{\vw}\Bigr\rangle_{\Sthree\cup\Sfour} - \nu\langle\tilde\vu\cdot\Lap\vw\rangle,\\
  -\langle(\dive\tilde\vu)\,q\rangle &= -\langle q\,\vn\cdot\tilde\vu\rangle_{\Sthree\cup\Sfour} + \langle\tilde\vu\cdot\grad q\rangle .
\end{align}
Collecting the terms gives
\begin{equation}\label{eq:app-dLu}
  \begin{split}
  \mathcal{L}^{\mathrm{flow}}_y[\tilde y] &= \int_\Om\vw(T)\cdot\tilde\vu(T)\ud\Om - \langle\tilde p\,\dive\vw\rangle\\
  &\quad + \bigl\langle\tilde\vu\cdot\bigl(-\partial_t\vw - (\grad\vw)\vu + (\grad\vu)^{\mathsf T}\vw - \nu\Lap\vw + \grad q\bigr)\bigr\rangle\\
  &\quad + \Bigl\langle\bigl((\vu\cdot\vn)\vw + \nu\dn{\vw} - q\vn\bigr)\cdot\tilde\vu\Bigr\rangle_{\Sthree\cup\Sfour}\\
  &\quad + \Bigl\langle\Bigl(\tilde p\,\vn - \nu\dn{\tilde\vu}\Bigr)\cdot\vw\Bigr\rangle_{\Gamma\cup\Sone\cup\Stwo}\\
  &\quad + \Bigl\langle\Bigl(\tilde p\,\vn - \nu\dn{\tilde\vu}\Bigr)\cdot(\vw-\bm{\mu})\Bigr\rangle_{\Sthree\cup\Sfour}.
  \end{split}
\end{equation}

\paragraph{Derivative of the scalar constraint}
\begin{equation}
  \mathcal{L}^{\mathrm{scal}}_y[\tilde y] = \bigl\langle(\partial_t\tilde\theta + \tilde\vu\cdot\grad\theta
  + \vu\cdot\grad\tilde\theta - D\Lap\tilde\theta)\,\eta\bigr\rangle .
\end{equation}
With
\begin{align}
  \langle\partial_t\tilde\theta\,\eta\rangle &= \int_\Om\eta(T)\,\tilde\theta(T)\ud\Om - \langle\tilde\theta\,\partial_t\eta\rangle,\\
  \langle(\vu\cdot\grad\tilde\theta)\,\eta\rangle &= \langle(\vu\cdot\vn)\,\eta\,\tilde\theta\rangle_{\Sthree\cup\Sfour}
      - \langle\tilde\theta\,\vu\cdot\grad\eta\rangle,\\
  -D\langle\Lap\tilde\theta\,\eta\rangle &= -D\Bigl\langle\eta\dn{\tilde\theta}\Bigr\rangle_{\Sone\cup\Stwo}
      + D\Bigl\langle\dn{\eta}\,\tilde\theta\Bigr\rangle_{\Gamma\cup\Sthree\cup\Sfour} - D\langle\tilde\theta\,\Lap\eta\rangle,
\end{align}
we obtain
\begin{multline}\label{eq:app-dLt}
  \mathcal{L}^{\mathrm{scal}}_y[\tilde y] = \int_\Om\eta(T)\,\tilde\theta(T)\ud\Om \\
  + \bigl\langle\tilde\theta\,\bigl(-\partial_t\eta - \vu\cdot\grad\eta - D\Lap\eta\bigr)\bigr\rangle
  + \langle\eta\,\grad\theta\cdot\tilde\vu\rangle \\
  + \Bigl\langle\Bigl((\vu\cdot\vn)\eta + D\dn{\eta}\Bigr)\tilde\theta\Bigr\rangle_{\Sthree\cup\Sfour}\\
  + D\Bigl\langle\dn{\eta}\,\tilde\theta\Bigr\rangle_{\Gamma}
  - D\Bigl\langle\eta\dn{\tilde\theta}\Bigr\rangle_{\Sone\cup\Stwo}.
\end{multline}

\paragraph{Adjoint problem and gradient}
The condition $\mathcal{L}_y[\tilde y]=J_y[\tilde y]+\mathcal{L}^{\mathrm{flow}}_y[\tilde y]
+\mathcal{L}^{\mathrm{scal}}_y[\tilde y]=0$ for all admissible directions requires each independent
coefficient in \eqref{eq:app-dJ}, \eqref{eq:app-dLu} and \eqref{eq:app-dLt} to vanish:
\begin{itemize}
  \item the coefficients of $\tilde\theta$ in $\Om$, of $\tilde\theta(T)$ and of $\partial_n\tilde\theta$ on
  $\Sone\cup\Stwo$ give \eqref{eq:adj-scalar}, $\eta(T)=0$ and $\eta=0$ on $\Sone\cup\Stwo$;
  \item the coefficients of $\tilde\theta$ on $\Gamma$, $\Sthree$ and $\Sfour$, the latter including the
  contribution $r(\vu\cdot\vn)$ of \eqref{eq:app-dJ}, give the remaining conditions
  \eqref{eq:adj-scalar-bc};
  \item the coefficients of $\tilde\vu$ and $\tilde p$ in $\Om$ and of $\tilde\vu(T)$ give
  \eqref{eq:adj-flow}, including the source $\eta\grad\theta$ from \eqref{eq:app-dLt}, and
  $\vw(T)=\bm{0}$;
  \item the coefficient of the traction on $\Gamma\cup\Sone\cup\Stwo$, which is not restricted there,
  gives $\vw=\bm{0}$ on these boundaries, and the coefficient of the outflow traction gives
  $\bm{\mu}=\vw$ on $\Sthree\cup\Sfour$;
  \item the coefficients of $\tilde\vu$ on $\Sthree$ and $\Sfour$, the latter including $r\theta\vn$ from
  \eqref{eq:app-dJ}, give \eqref{eq:adj-flow-bc}.
\end{itemize}
Finally, $P$ enters \eqref{eq:lagrangian} only through the outflow condition on $\Sthree$, so that
$\mathcal{L}_P[\tilde P]=\langle\tilde P\,\bm{\mu}\cdot\vn\rangle_{\Sthree}
=\langle\tilde P\,\vw\cdot\vn\rangle_{\Sthree}$, which is \eqref{eq:gradient}.